\documentclass[final,authoryear,12pt,fleqn]{elsarticle}
\usepackage{natbib}
\usepackage{amssymb, amsmath}
\usepackage{amsfonts}
\usepackage{amsthm}
\usepackage{ushort}
\usepackage{graphics}
\usepackage{bm}
\usepackage{float}
\usepackage{appendix}
\usepackage{comment}
\usepackage[multiple]{footmisc}
\usepackage{rotating}
\usepackage{subcaption}
\usepackage{booktabs}
\usepackage{threeparttable}
\usepackage{pdflscape}
\usepackage{mathpazo}
\usepackage{setspace}
\usepackage{ulem}
\usepackage{multirow}
\usepackage{array}
\usepackage[margin=0.85in]{geometry}
\usepackage{algorithm2e}
\usepackage{xr}
\DeclareMathOperator*{\plim}{plim}
\DeclareMathOperator{\tr}{tr}

\newcommand{\E}{\mathbb{E}}

\SetKwComment{Comment}{/* }{ */}
\RestyleAlgo{ruled}

\newtheorem{theorem}{Theorem}
\newtheorem{lemma}{Lemma}
\newtheorem{proposition}{Proposition}

\theoremstyle{definition}
\newtheorem{assumption}{Assumption}[section]
\newtheorem{definition}{Definition}
\newtheorem{remark}{Remark}
\begin{document}
\bibpunct{(}{)}{,}{a}{}{,}
\bibliographystyle{ecta}
\numberwithin{equation}{section}
\numberwithin{lemma}{section}
\numberwithin{corollary}{section}
\numberwithin{remark}{section}
\numberwithin{theorem}{section}
\numberwithin{proposition}{section}
\def\sym#1{\ifmmode^{#1}\else\(^{#1}\)\fi}
\makeatletter
\def\ps@pprintTitle{%
 \let\@oddhead\@empty
 \let\@evenhead\@empty
 \def\@oddfoot{}%
 \let\@evenfoot\@oddfoot}
\makeatother
\begin{frontmatter}
\title{{\sc \LARGE{Bias-Corrected Estimation and Inference in Dynamic Panel Threshold Models}}}

\author[a]{Yiannis Karavias\corref{cor1}}
\author[a]{Vasilis Sarafidis}
\cortext[cor1]{Corresponding author. E-mail: yiannis.karavias@brunel.ac.uk. Department of Economics, Finance and Accounting, Brunel University of London, London, UK}
\address[a]{Department of Economics, Finance and Accounting, Brunel University of London, London, UB8 3PH, UK}

\begin{abstract}
This paper investigates the incidental parameter problem in dynamic panel threshold models. We derive the exact fixed-$T$ inconsistency of the within estimator in a threshold autoregression, generalising the seminal result of Nickell (1981). We show that the bias depends on regime probabilities and the second moment of the individual effects, and that it attenuates the estimated difference in persistence across regimes. For models with strictly exogenous regressors, we develop a corrected within estimator based on an exact adjustment to the estimating equations. When the threshold is unknown, the Nickell bias may additionally distort the criterion used to locate the threshold. We propose a corrected least squares criterion and establish its asymptotic properties, allowing for serially dependent and trending threshold variables. We further develop confidence sets for the threshold and a bootstrap test for threshold effects. Monte Carlo experiments demonstrate the favourable finite-sample performance of the proposed methods, particularly relative to the half-panel jackknife in short panels.
\end{abstract}

\begin{keyword}
Dynamic Panel Data; Nickell bias; Threshold Regression; Bias Correction; Fixed Effects; Jackknife.\\
\textit{JEL classification:} C12; C13; C23.\\
\end{keyword}
\end{frontmatter}

\section{Introduction}\label{section::intro}
Dynamic panel data models and threshold regression models are two widely used econometric frameworks for analysing persistence, nonlinearities and unobserved individual heterogeneity. Although their combination provides a natural framework for investigating asymmetric economic adjustment, relatively little is known about how the incidental parameter problem manifests itself when the parameters governing the dynamics of the process change across regimes. In particular, does the conventional Nickell bias primarily affect the estimated persistence of the process, or does it also distort the estimated differences between regimes? Furthermore, when the threshold is unknown, can the incidental parameter problem affect the ability of least squares to locate the threshold itself? These questions motivate the present paper.

Since the seminal paper of \cite{nickell} it has been well known that the ``within'' estimator of a linear dynamic panel data model is inconsistent when the time dimension of the panel, $T$, is fixed. The problem arises because the within transformation, which removes the unobserved individual effects, induces correlation between the transformed lagged dependent variable and the transformed error term.

The literature has responded in several different ways. One is to remove the fixed effects by first differencing and then use lagged values as instruments \citep{andersonhsiao,ab,blundellbond}. The number of such instruments grows with $T$, however, and when $T$ is not small relative to $N$ the GMM estimator suffers from a many-instruments bias \citep{alvarez,hayakawa2009}. The approach we adopt instead retains the within estimator and corrects its bias. \citet{kiviet} approximated the bias in finite samples and evaluated the approximation at a consistent preliminary estimate (see also \citealp{bunkiviet}). \citet{buncarree} obtained a fixed-$T$ consistent estimator by evaluating the bias at the corrected estimate itself, and \citet{juodis2013} made this correction robust to heteroskedasticity over time and across units. Related contributions include \citet{hausmanpinkovskiy2017}, who derive the bias directly from the first-order conditions, and \citet{breitungkripfganzhayakawa2022}, who develop a general bias-corrected method of moments framework for linear dynamic panel models, accommodating higher-order autoregressive processes.
When $N$ and $T$ grow jointly, analytical corrections are available \citep{hahnkuersteiner,alvarez,fvw}, and the split-panel jackknife of \citet{dhaenejochmansspj} removes the leading bias without requiring an expression for it. Fixed-$T$ corrections can also be based on modified profile likelihoods \citep{lancaster,dhaenejochmans}. \citet{phillipssul2007} derived the bias in models with incidental trends, unit roots and cross-sectional dependence. They showed that the bias can be large enough to reverse the sign of the estimated autoregressive coefficient when trends are fitted, and that under cross-sectional dependence the probability limit of the within estimator is random.Other approaches include median-unbiased estimation \citep{phillipssul2003}, indirect inference \citep{gphillipsyu}, and transformations that remove the fixed effects without inducing a bias at or near unity \citep{hanphillipssul}.
	
Fixed-$T$ bias corrections have been particularly important for nonstationary panels. \citet{harristzavalis} corrected the within estimator under the null of a unit root, which yields panel unit root tests that are valid for fixed $T$. \citet{deblanderdhaene} allowed for AR(1) errors.  \citet{karaviastzavalis2014,karaviastzavalis2016,karaviastzavalis2019} extended this approach to structural breaks, general forms of serially correlated errors and general deterministic components. Bias corrections have also been developed for panel vector autoregressions, both for large $T$ \citep{dhaenejochmansvar} and for fixed $T$ in the unit root and cointegration case \citep{juodis2018}, and \citet{jks} use the split-panel jackknife to test for Granger causality in heterogeneous panels. Common to all these approaches is that the autoregressive coefficient is assumed to be constant.

Threshold models have a long history in time series \citep{tong,chan,hansen1996,hansen2000}. \citet{hansen1999} introduced threshold regression for static panels. Subsequent extensions to dynamic panels employ first-difference GMM \citep{seoshin} and maximum likelihood \citep{ramirez}. More recently, \citet{gongseo2026} develop bootstrap inference procedures for the GMM estimator that accommodate both continuous and discontinuous threshold specifications. Empirical applications include asymmetric adjustment of corporate leverage \citep{dang}, nonlinear effects of inflation \citep{kremer} and government size \citep{asimakopouloskaravias} on growth, the energy--growth nexus \citep{aydinesen}, and the effect of renewable energy on carbon emissions \citep{chenpinarstengos}, among many others. In many of these applications, the principal object of interest is not simply whether the effects of particular regressors differ across regimes, but whether the speed at which the system responds to shocks changes with economic conditions.For example, firms may adjust their capital structure at different rates depending on their financial constraints, while the persistence of economic activity may vary with the level of indebtedness or inflation. A bias in the estimated difference between regime-specific autoregressive coefficients may therefore lead to misleading conclusions about the extent of asymmetric adjustment and, consequently, about the transmission and persistence of economic shocks.

The literature on dynamic panel threshold models has largely avoided the within estimator because of the Nickell bias. However, the alternative estimators have well-known limitations of their own. This is natural given the obstacle of the Nickell bias, but the alternatives also have well-known weaknesses. GMM estimators based on first differences rely on lagged levels as instruments. These instruments become weak when the series are persistent \citep{blundellbond}, and their number grows quadratically with $T$, which biases the estimator towards least squares and weakens the overidentification test \citep{roodman}. Two-step standard errors are severely downward biased in finite samples \citep{windmeijer}. When $T$ is not small relative to $N$, GMM also has an asymptotic bias of its own \citep{alvarez,jks}. Likelihood-based estimators avoid instruments, but they require a model for the initial observations, which, if misspecified, leads to inconsistency for fixed $T$ \citep{hsiaopesarantahmiscioglu,ramirez}.

When the threshold variable and the additional regressors are strictly exogenous, the within estimator provides an attractive starting point. It does not require the construction of instrumental variables, the specification of a parametric distribution for the initial observations, or a parametric likelihood. In linear dynamic panel data models, bias-corrected versions of the within estimator often perform favourably relative to GMM in terms of root mean squared error \citep{kiviet,bunkiviet}. It is therefore of interest to investigate whether these advantages can be retained in dynamic threshold models. Our objective is not to replace instrument-based methods in settings involving endogenous threshold variables or regressors, but to develop a computationally simple and statistically reliable alternative when strict exogeneity is maintained.

The present paper addresses these questions for a dynamic panel model in which the threshold can change both the autoregressive coefficient and the coefficients of the strictly exogenous regressors. Our contributions are threefold.

First, we characterise the Nickell bias in this model. Under our maintained assumptions, the bias of the within score is known up to the model parameters, even in the presence of additional regressors whose coefficients may vary across regimes. The bias of the autoregressive coefficients may spill over to the coefficients of these regressors. For a pure threshold autoregression, under suitable distributional and stationarity conditions, the probability limit of the within estimator is available in closed form and nests the result of \citet{nickell} as the special case. Unlike in the linear model, the bias depends on regime probabilities and on the second moment of the individual effects. An important implication is that the within estimator attenuates the estimated difference in persistence across regimes.

Second, we propose a corrected within (CW) estimator that combines two ideas from the literature. The first, from \citet{karaviastzavalis2019}, is to correct only the bias of the numerator of the within estimator, the score, and not that of the denominator. The bias of the score is derived under strict exogeneity and is known, whereas the denominator depends on the regressors, the fixed effects and the initial condition, and has no closed form in general. The second idea, from \citet{buncarree}, is to evaluate the bias at the corrected estimate rather than at the within estimate, since the within estimator is itself inconsistent for fixed $T$. The resulting estimator solves the corrected score equations. The CW is computed by Newton iterations in which the correction and its exact derivatives are obtained from a single recursion per unit. It is consistent and asymptotically normal for fixed $T$, so standard inference on the slopes can be applied.

Third, we show that the incidental parameter problem extends beyond the estimation of the slope coefficients. When the threshold is unknown, the bias in the within score varies with the candidate threshold, potentially distorting the least squares criterion used to locate the threshold. Correcting the slope estimates alone does not resolve this problem. We therefore develop a corrected least squares criterion that explicitly accounts for the Nickell bias and restores identification of the threshold under suitable conditions. We establish the asymptotic properties of the resulting threshold estimator, develop confidence sets under diminishing threshold effects, and propose a multiplier bootstrap test for the presence of threshold effects. The approach accommodates threshold variables that are serially dependent, correlated with the individual effects, or nonstationary. \citet{mengyang2026} address a related problem in spatial panel threshold models by adjusting the concentrated quasi-likelihood criterion to account for the incidental parameter problem.

We compare the CW estimator with the uncorrected within estimator and with the half-panel jackknife (HPJ) of \citet{dhaenejochmansspj}, which requires no closed-form expression for the bias. The CW estimator exhibits negligible bias and generally satisfactory inference, whether the threshold is known or estimated. The HPJ substantially reduces the bias in estimated persistence but may overcorrect the difference between regime-specific autoregressive coefficients, particularly when $T$ is small. The CLS estimator performs favourably, especially when the threshold effect is diminishing and the threshold variable is trending, while the associated confidence sets generally have coverage close to the nominal level. The bootstrap test exhibits good power and satisfactory size in large cross-sections, although some over-rejection is observed for smaller $N$.

Threshold regression has also been studied in cross-sectionally dependent panels, typically using interactive fixed effects. \citet{miaolisu} consider homogeneous coefficients when both $N$ and $T$ are large, \citet{dkw2026} develop estimation and inference when $T$ is fixed, and \citet{bkz2026} allow the slopes and thresholds to be heterogeneous across units, using the common correlated effects approach of \citet{pesaran2006}. A practitioner's guide and a review of this literature can be found in \citet{ditzenkaravias2025}. Extending our bias-correction approach to accommodate cross-sectional dependence is beyond the scope of this paper.

The rest of the paper is organised as follows. Section~\ref{sec:model} presents the model and introduces the notation. Section~\ref{sec:bias} derives the bias of the within score and the inconsistency of the within estimator, and obtains the latter in closed form in the pure threshold autoregression. Section~\ref{sec:corr} develops the corrected within estimator and its asymptotic theory when the threshold is known. Section~\ref{sec:unknown} develops estimation and inference procedures for an unknown threshold, including a bootstrap test for threshold effects, and outlines a step-by-step implementation for applied work. Section~\ref{sec:num} studies the finite-sample performance of the new methods by Monte Carlo simulation, using the half-panel jackknife as a benchmark. Section~\ref{sec:conc} concludes. Proofs are collected in Appendix~\ref{app:proofs}.

\section{Model and notation}\label{sec:model}
Let $z_{i,t}$ be an observed threshold variable, $\gamma$ a threshold, and $d_{i,t}(\gamma)=\mathbb{I}\{z_{i,t}>\gamma\}$, where $\mathbb{I}\{\cdot\}$ denotes the indicator function. The model we consider is
\begin{equation}\label{eq:model}
	y_{i,t}=\rho_1 y_{i,t-1}+\rho_2 y_{i,t-1}d_{i,t}(\gamma)+\beta_1'x_{i,t}+\beta_2'h_{i,t}d_{i,t}(\gamma)+a_i+\varepsilon_{i,t},
\end{equation}
where $i=1,\dots,N$, $t=1,\dots,T$, $y_{i,0}$ is the observed initial condition and $a_i$ is a fixed effect. The $k\times1$ vector $x_{i,t}$ contains the regressors, and $h_{i,t}=R'x_{i,t}$ is the $l\times1$ subvector of $x_{i,t}$ whose effect changes at the threshold. The matrix $R$ is a $k\times l$ selection matrix of zeros and ones, with full column rank $l$, that selects the elements of $x_{i,t}$ whose coefficients are subject to the threshold effect. If $R=I_{k}$, all $k$ regressors have a threshold effect and the model is a pure threshold model, while if $R=(0_{l\times(k-l)},I_{l})'$, only the last $l$ regressors in $x_{i,t}$ have a threshold effect. We refer to $h_{i,t}d_{i,t}(\gamma)$ as the threshold regressors.
	
Let $\rho=(\rho_1,\rho_2)'$ and $\beta=(\beta_1',\beta_2')'$. The autoregressive coefficient is $\phi_{i,t}(\rho)=\rho_1+\rho_2 d_{i,t}(\gamma)$. It equals $\rho_1$ when $z_{i,t}\le \gamma$ and $\rho_1+\rho_2$ when $z_{i,t}>\gamma$, so that $\rho_2$ measures the difference in persistence between the two regimes. The vector $\beta_2$ plays the same role for the regressors, as the coefficient vector on $x_{i,t}$ is $\beta_1$ in the lower regime and $\beta_1+R\beta_2$ in the upper regime. The model has a threshold effect if and only if the differences between regime-specific coefficients $\delta=(\rho_2',\beta_2')'\neq0$.

Applied work rarely uses a pure threshold autoregression. Models typically also contain covariates, time effects or regime-specific intercepts, and the effects of the covariates often differ across regimes. In (\ref{eq:model}), the vector $x_{i,t}$ may contain contemporaneous or lagged  regressors, the threshold variable itself and time dummies. Time-invariant variables, including a constant, are absorbed by $a_i$ and must be excluded from $x_{i,t}$. Their interactions with $d_{i,t}(\gamma)$, however, vary over time. A regime-specific intercept, $d_{i,t}(\gamma)$ itself, and interactions of $d_{i,t}(\gamma)$ with time-invariant variables can therefore be added as further threshold regressors without changing the theory, which requires only that the threshold regressors are strictly exogenous.

Collect the lagged dependent variables into  $\ell_{i,t}(\gamma)=(y_{i,t-1},y_{i,t-1}d_{i,t}(\gamma))'$, and the regressors in $v_{i,t}(\gamma)=(x_{i,t}',h_{i,t}'d_{i,t}(\gamma))'$, and then bring all of these together into $w_{i,t}(\gamma)=(\ell_{i,t}(\gamma)',v_{i,t}(\gamma)')'$. The full vector of coefficients is $\theta=(\rho',\beta')'$, and has dimension $k+l+2$. Then (\ref{eq:model}) becomes
\begin{equation}
y_{i,t}=w_{i,t}(\gamma)'\theta+a_i+\varepsilon_{i,t}.
\end{equation}

Stacking over $t$, $y_i=(y_{i,1},\dots,y_{i,T})'$, $y_{i,-1}=(y_{i,0},\dots,y_{i,T-1})'$, $z_i=(z_{i,1},\dots,z_{i,T})'$, $d_i(\gamma)=(d_{i,1}(\gamma),\dots,d_{i,T}(\gamma))'$ and the vector of errors $\varepsilon_i=(\varepsilon_{i,1},\dots,\varepsilon_{i,T})'$. Furthermore, let $D_i(\gamma)=diag(d_i(\gamma))$ be the $T\times T$ diagonal matrix with $d_i(\gamma)$ on its main diagonal, while $X_i$ and $H_i=X_iR$ are the $T\times k$ and $T\times l$ matrices whose $t$th rows are $x_{i,t}'$ and $h_{i,t}'$ respectively. Finally, let
\begin{align}
L_i(\gamma)&=(y_{i,-1},\,D_i(\gamma)y_{i,-1})\quad(T\times2),\\ V_i(\gamma)&=(X_i,\,D_i(\gamma)H_i)\quad(T\times(k+l)),\\
W_i(\gamma)&=(L_i(\gamma),\,V_i(\gamma))\quad(T\times(k+l+2)),
\end{align}
whose $t$th rows are $\ell_{i,t}(\gamma)'$, $v_{i,t}(\gamma)'$ and $w_{i,t}(\gamma)'$, respectively. Let $e_T$ be the $T\times1$ vector of ones and $I_T$ the identity matrix. Then, the stacked version of (\ref{eq:model}) is
\begin{equation}\label{eq:vec}
y_i=W_i(\gamma)\theta+a_ie_T+\varepsilon_i .
\end{equation}
	
The within estimator can be obtained by premultiplying \eqref{eq:vec} the above with the annihilator matrix $Q=I_T-T^{-1}e_Te_T'$ and minimising the sum of squared residuals of the transformed model:
\begin{equation}
\hat\theta=\left(\sum_i^NW_i(\gamma)'QW_i(\gamma)\right)^{-1}\left(\sum_i^NW_i(\gamma)'Qy_i\right).
\end{equation}
In the special case without regressors, $k=l=0$ and $\hat\rho=(\sum_i^NL_i(\gamma)'QL_i(\gamma))^{-1}\sum_i^NL_i(\gamma)'Qy_i$. For a $T\times1$ vector $a$, we will henceforth define $\tilde a=Qa$ with elements $\tilde a_t=a_t-T^{-1}\sum_{s=1}^Ta_s$, the deviations from the time mean. Additionally, for a matrix with $T$ rows $A$ we define $\tilde A=QA$.
	
Sections~\ref{sec:bias}--\ref{sec:corr} treat$\gamma$ as known to isolate the incidental parameter problem in the estimation of the slope coefficients. Section~\ref{sec:unknown} considers estimation and inference when the threshold is unknown.

\section{The Nickell bias in the dynamic threshold model}\label{sec:bias}
This section shows that the bias of the within score is known up to the parameters of the model, uses this result to characterise the probability limit of the within estimator, and obtains the limit in closed form in the pure threshold autoregression. We denote the true parameter values by $\theta_0=(\rho_0',\beta_0')'$, with $\rho_0=(\rho_{1,0},\rho_{2,0})'$ and $\beta_0=(\beta_{1,0}',\beta_{2,0}')'$, and use $\theta$, $\rho$ and $\beta$ for generic values.

\subsection{Assumptions}\label{sec:ass}
\begin{assumption}\label{ass:1}
(i) The vectors $(a_i,y_{i,0},z_i,X_i,\varepsilon_{i,1},\dots,\varepsilon_{i,T})$ are i.i.d.\ across $i$.
(ii) The errors $\varepsilon_{i,t}$ are i.i.d.\ over $t$ with mean zero and variance $\sigma^2>0$, and are independent of $(a_i,y_{i,0},z_i,X_i)$.
(iii) $a_i$, $y_{i,0}$, $\varepsilon_{i,t}$ and the elements of $x_{i,t}$ have finite fourth moments.
(iv) The threshold $\gamma$ is known.
\end{assumption}
	
\begin{assumption}\label{ass:2}
(i) The sequence $\{z_{i,t}\}_{t\in\mathbb Z}$ is i.i.d.\ over $i$ and $t$, and independent of $a_i$ and $\{\varepsilon_{i,t}\}$, with $p=\Pr(z_{i,t}>\gamma)\in(0,1)$.
(ii) $m_2=(1-p)\rho_{1,0}^2+p(\rho_{1,0}+\rho_{2,0})^2<1$, and, conditional on $a_i$, $y_{i,0}$ is drawn from the stationary distribution independently of $z_i$.
\end{assumption}
	
Assumption~\ref{ass:1} is standard and requires the threshold variable and the regressors to be strictly exogenous. The requirement in part (ii) that the errors are i.i.d. over time is needed to obtain a closed-form bias even in the linear model \citep{nickell,kiviet}. It could be relaxed to allow for
heteroskedasticity, which we do not pursue here. The exogeneity of $z_{i,t}$ rules out exposure to past shocks, such as in the self-exciting case where $z_{i,t}=y_{i,t-1}$. Assumption~\ref{ass:1} nevertheless allows $z_{i,t}$ to be serially dependent and correlated with $a_i$, and imposes no restrictions on the distribution of the initial condition beyond the maintained moment and exogeneity conditions.
	
Assumption~\ref{ass:2} is used only to obtain the probability limit of the within estimator in closed form, and is restrictive in practice. Under it, the pure threshold autoregression is a random coefficient autoregression with i.i.d.\ coefficient $\phi_{i,t}(\rho_0)$, and part (ii) is its second-moment stationarity condition \citep{nichollsquinn}, which allows one regime to be explosive if it is visited sufficiently rarely. We write $\bar\phi=\E\phi_{i,t}(\rho_0)=\rho_{1,0}+p\rho_{2,0}$ for the average persistence of the process.

Since $Qy_i=QW_i(\gamma)\theta_0+Q\varepsilon_i$, where $\theta_0$ denotes the true parameter vector, the estimation error of the within estimator is
\begin{equation}\label{eq:err}
	\hat\theta-\theta_0=\left(\frac1N\sum_i^NW_i(\gamma)'QW_i(\gamma)\right)^{-1}\left(\frac1N\sum_i^NW_i(\gamma)'Q\varepsilon_i\right) .
\end{equation}
As $N\to\infty$, the first term converges to a matrix of second moments, which affects the size of the inconsistency but not its existence. The source of the problem is the second average, the within score evaluated at the true value in terms of the slope coefficients. Its expectation is not zero, because the lagged dependent variable is correlated with the time average of the errors, which enters every demeaned error. We will now calculate the mean of the numerator.

To develop the intuition of how this is done, it will be useful to write (\ref{eq:model}) as
\begin{equation}\label{eq:eff}
y_{i,t}=a^*_{i,t}(\gamma)+\phi_{i,t}(\rho)y_{i,t-1}+\varepsilon_{i,t},
\end{equation}
where
\begin{equation}
a^*_{i,t}(\gamma)=a_i+\beta_1'x_{i,t}+\beta_2'h_{i,t}d_{i,t}(\gamma).
\end{equation}
The expression in \eqref{eq:eff} shows that the regressors only shift the intercept of the autoregression, and this is true whether or not their coefficients switch. The threshold in the lagged dependent variable, however, alters the persistence of the model. This distinction makes the bias of the within score tractable: it is determined by the autoregressive dynamics rather than the intercept.

Let $\mathcal G_i=\sigma(a_i,y_{i,0},z_i,X_i)$ be the $\sigma$-algebra generated by the fixed effect $a_i$, the initial observation $y_{i,0}$, and the paths $z_i=(z_{i,1},\dots,z_{i,T})'$ and $X_i$ of the threshold variable and the regressors over $t=1,\dots,T$. Since $d_{i,t}(\gamma)$ is a function of $z_i$, and since $z_i$ and $X_i$ are strictly exogenous, $h_{i,t}d_{i,t}(\gamma)$ is $\mathcal G_i$-measurable, and so it inherits the strict exogeneity of $z_{i,t}$ and $x_{i,t}$.
By (\ref{eq:eff}), conditionally on $G_i$, the model is then a linear difference equation $y_{i,t}=a^*_{i,t}(\gamma)+\phi_{i,t}(\rho_0)y_{i,t-1}+\varepsilon_{i,t}$ with a known, time-varying intercept and slope, which can be written by backwards substitution as:
\begin{equation}\label{eq:solved}
	y_{i,t-1}=\left(\prod_{k=1}^{t-1}\phi_{i,k}(\rho_0)\right)y_{i,0}+\sum_{s=1}^{t-1}\pi_{i,ts}\left(a^*_{i,s}(\gamma)+\varepsilon_{i,s}\right),
\end{equation}
where
\begin{equation}
\pi_{i,ts}=\prod_{k=s+1}^{t-1}\phi_{i,k}(\rho_0).
\end{equation}
Hence, each $y_{i,t-1}$ is  a function of the exogenous intercept plus a linear combination of the shocks $\varepsilon_{i,1},\dots,\varepsilon_{i,t-1}$, whose coefficients $\partial y_{i,t-1}/\partial\varepsilon_{i,s}$ are also exogenous.

With these comments in mind, we proceed to calculate the expectation of $N^{-1}\sum_i^NW_i(\gamma)'Q\varepsilon_i$. Notice first that $W_i(\gamma)'Q\varepsilon_i=\sum_{t=1}^Tw_{i,t}(\gamma)\tilde\varepsilon_{i,t}=\sum_{t=1}^Tw_{i,t}(\gamma)(\varepsilon_{i,t}-\bar\varepsilon_i)$, where we define $\tilde\varepsilon_{i,t}=(\varepsilon_{i,t}-\bar\varepsilon_i)$ and $\bar\varepsilon_i=T^{-1}\sum_{s=1}^T\varepsilon_{i,s}$. This expectation conditionally on $G_i$ is zero for the strictly exogenous regressors. For the lagged dependent variable, because $y_{i,t-1}$ is predetermined, it is uncorrelated with $\varepsilon_{i,t}$ or future shocks, and the bias arises from correlation with past shocks:
\begin{equation}\label{eq:heur}
\E\left[y_{i,t-1}\tilde\varepsilon_{i,t}\mid\mathcal G_i\right]=-\frac1T\sum_{s=1}^{t-1}\E\left(y_{i,t-1}\varepsilon_{i,s}\mid\mathcal G_i\right)=-\frac{\sigma^2}T\sum_{s=1}^{t-1}\pi_{i,ts}=-\frac{\sigma^2}T\sum_{s=1}^{t-1}\frac{\partial y_{i,t-1}}{\partial\varepsilon_{i,s}},
\end{equation}
where the second equality comes from \eqref{eq:solved}. Notice also that holding $y_{i,0}$ fixed, again from \eqref{eq:solved}
\begin{equation}
\frac{\partial y_{i,t-1}}{\partial a_i}=\sum_{s=1}^{t-1}\pi_{i,ts}=\sum_{s=1}^{t-1}\frac{\partial y_{i,t-1}}{\partial\varepsilon_{i,s}},
\end{equation}
because $\partial a^*_{i,s}(\gamma)/\partial a_i=1$. Hence, by \eqref{eq:heur},
\begin{equation}
    \E\left[y_{i,t-1}\tilde\varepsilon_{i,t}\mid\mathcal G_i\right]=-\frac{\sigma^2}T\sum_{s=1}^{t-1}\frac{\partial y_{i,t-1}}{\partial\varepsilon_{i,s}}=-\frac{\sigma^2}T\,\frac{\partial y_{i,t-1}}{\partial a_i}.
\end{equation}
We therefore need to derive an expression for $\partial y_{i,t-1}/\partial a_i$. Differentiating (\ref{eq:eff}) with respect to $a_i$ gives
\begin{equation}
\frac{\partial y_{i,t}}{\partial a_i}=1+\phi_{i,t}(\rho_0)\,\frac{\partial y_{i,t-1}}{\partial a_i}.
\end{equation}
This is the recursion we employ in order to get the correction.

Define:
\begin{align}
    A_{i,1}(\rho)&=0\\
    A_{i,t+1}(\rho)&=1+\phi_{i,t}(\rho)A_{i,t}(\rho)
\end{align}
so that $A_{i,t}(\rho_0)=\partial y_{i,t-1}/\partial a_i$ and let $A_i(\rho)=(A_{i,1}(\rho),\dots,A_{i,T}(\rho))'$. Then, from  (\ref{eq:heur}) we have  $\E(y_{i,t-1}\tilde\varepsilon_{i,t}\mid\mathcal G_i)=-\sigma^2T^{-1}A_{i,t}(\rho_0)$, which gives the bias of the score for $\rho$. For the full vector
\begin{equation}
L_i(\gamma)'Q\varepsilon_i=\sum_{t=1}^T\begin{pmatrix}y_{i,t-1}\\ y_{i,t-1}d_{i,t}(\gamma)\end{pmatrix}\tilde\varepsilon_{i,t}.
\end{equation}
Taking expectations,
\begin{equation}\label{eq:scorebias}
\E\left(L_i(\gamma)'Q\varepsilon_i\mid\mathcal G_i\right)=-\frac{\sigma^2}T\sum_{t=1}^TA_{i,t}(\rho_0)\begin{pmatrix}1\\ d_{i,t}(\gamma)\end{pmatrix}=-\frac{\sigma^2}T\left(e_T,\,d_i(\gamma)\right)'A_i(\rho_0).
\end{equation}
We therefore define $C_i(\rho)=T^{-1}(e_T,d_i(\gamma))'A_i(\rho)$ and $C^w_i(\rho)=(C_i(\rho)',0_{k+l}')'$, so that (\ref{eq:scorebias}) is $-\sigma^2C_i(\rho_0)$ and the bias of the full score $W_i(\gamma)'Q\varepsilon_i$ is $-\sigma^2C^w_i(\rho_0)$. Lemma \ref{lem:score} below states the full result.
\begin{lemma}\label{lem:score}
Under Assumption~\ref{ass:1}, for $t=1,\dots,T$,
\begin{equation}\label{eq:period}
\E\left(y_{i,t-1}\tilde\varepsilon_{i,t}\,\big|\,\mathcal G_i\right)=-\frac{\sigma^2}{T}A_{i,t}(\rho_0)
\quad\text{and}\quad
\E\left(v_{i,t}(\gamma)\tilde\varepsilon_{i,t}\,\big|\,\mathcal G_i\right)=0 .
\end{equation}
Consequently,
\[
\E\left(W_i(\gamma)'Q\varepsilon_i\,\big|\,\mathcal G_i\right)=-\sigma^2C^w_i(\rho_0)
\quad\text{and}\quad
\E\left(\varepsilon_i'Q\varepsilon_i\,\big|\,\mathcal G_i\right)=(T-1)\sigma^2.
\]
If, in addition, Assumption~\ref{ass:2}(i) holds, then $\E\left[ C_i(\rho)\right]=T^{-1}\kappa_T(\rho_1+p\rho_2)(1,p)'$ for every $\rho$, where
\begin{equation}
\kappa_T(\phi)=\sum_{j=0}^{T-2}(T-1-j)\phi^j=\frac{T-1-T\phi+\phi^T}{(1-\phi)^2}.
\end{equation}
In particular, $\E[ C_i(\rho_0)]=T^{-1}\kappa_T(\bar\phi)(1,p)'$.
\end{lemma}

The above expressions show that the bias of the score $\E\left(W_i(\gamma)'Q\varepsilon_i\,\big|\,\mathcal G_i\right)$ does not depend on $X_i$ or $\beta$, but only on $\sigma^2$, $\rho_0$ and the regime-switching process.

Combining Lemma~\ref{lem:score} with (\ref{eq:err}) gives the probability limit of the within estimator in the general model. Let  $\Sigma_W=\E\left(W_i(\gamma)'QW_i(\gamma)\right)$, and partition it conformably with $\theta=(\rho',\beta')'$ as
\begin{equation}
\Sigma_W=\begin{pmatrix}\Sigma_{LL}&\Sigma_{LV}\\\Sigma_{VL}&\Sigma_{VV}\end{pmatrix},
\end{equation}
where $\Sigma_{LL}=\E\left(L_i(\gamma)'QL_i(\gamma)\right)$, $
\Sigma_{VL}=\Sigma_{LV}'=\E\left(V_i(\gamma)'QL_i(\gamma)\right)$, and $
\Sigma_{VV}=\E\left(V_i(\gamma)'QV_i(\gamma)\right)$. The next proposition derives the bias:
\begin{proposition}\label{prop:general}
Suppose that Assumption~\ref{ass:1} holds and that $\Sigma_W$ is nonsingular. Then
\[
\plim(\hat\theta-\theta_0)=-\sigma^2\Sigma_W^{-1}\E\left[ C^w_i(\rho_0)\right].
\]
Moreover, let $\Lambda=\Sigma_{VV}^{-1}\Sigma_{VL}$ and $\Sigma_{LL\cdot V}=\Sigma_{LL}-\Sigma_{LV}\Lambda$. Then
\[
\plim(\hat\rho-\rho_0)=-\sigma^2\Sigma_{LL\cdot V}^{-1}\,\E C_i(\rho_0),
\; \text{and} \;
\plim(\hat\beta-\beta_0)=-\Lambda\,\plim(\hat\rho-\rho_0).
\]
If $k=0$, then $\Sigma_{LL\cdot V}=\Sigma_{LL}$ and $\beta$ is absent.
\end{proposition}
	
Proposition~\ref{prop:general} requires only strict exogeneity and shows how the bias of the within score translates into the inconsistency of the estimator. First, the regressors affect the inconsistency only through the second moments $\Sigma_W$. Unlike the score bias which is independent of the regressors and hence has a closed-form expression, the matrix $\Sigma_W$  depends on the joint distribution of the regressors and the lagged dependent variable, and cannot be simplified further. Second, the coefficients of the regressors are inconsistent, even though the regressors are strictly exogenous, which is the same as in the linear model, unless $\Lambda\operatorname{plim}(\widehat\rho-\rho_0)=0$, which holds, for example, when the demeaned regressors are uncorrelated with the demeaned lagged dependent variables. Third, in the pure threshold autoregression the proposition gives $\plim(\hat\rho-\rho_0)=-\sigma^2\Sigma_{LL}^{-1}\E[ C_i(\rho_0)]$, which is evaluated in the next section to obtain a closed form under Assumption~\ref{ass:2}.

Based on Proposition~\ref{prop:general}, one could consider correcting the within estimator directly, estimating $\sigma^2\Sigma_W^{-1}\E C^w_i(\rho_0)$. The matrix $\Sigma_W$ can be estimated consistently by the sample average $\hat\Sigma_W=N^{-1}\sum_iW_i(\gamma)'QW_i(\gamma)$. The difficulty is that the inconsistency also depends on $\rho_0$ and $\sigma^2$, and for fixed $T$ the estimates of these are based on $\hat\theta$ and hence are themselves inconsistent. Such plug-in corrections are standard when $T$ grows with $N$ \citep{hahnkuersteiner}, because $\hat\theta$ is then consistent and so are the rest of the estimators, but that is not possible for fixed $T$.

The remedy is to invert the bias relation of Proposition~\ref{prop:general}. That is, we look for the value of $\theta$ that, if it were the true value, would produce the observed within estimate, and solve
\[
\hat\theta=\theta-\hat\sigma^2(\theta)\,\hat\Sigma_W^{-1}N^{-1}\textstyle\sum_{i=1}^NC^w_i(\rho)
\]
for $\theta$, where $\hat\sigma^2(\theta)$ is the residual variance at $\theta$. The correction is thus evaluated at the corrected estimate rather than at $\hat\theta$, in the spirit of \citet{buncarree}. Only $\sigma^2$ and $\rho$ need to be treated as unknown, because $\hat\Sigma_W$ is consistent for $\Sigma_W$ whatever the true value. Section~\ref{sec:corr} shows that this fixed point is the zero of a corrected score, and this is how we construct the estimator.

Before introducing the corrected estimator, we consider the pure threshold autoregression. This allows us to derive the bias in closed form and compare it with the classical Nickell bias, providing insight into the role of regime switching.  In the pure threshold autoregression, (\ref{eq:err}) becomes
\begin{equation}
\hat\rho-\rho_0=\left(\frac1{NT}\sum_{i=1}^NL_i(\gamma)'QL_i(\gamma)\right)^{-1}\frac1{NT}\sum_{i=1}^NL_i(\gamma)'Q\varepsilon_i.
\end{equation}
With $k=l=0$, Proposition~\ref{prop:general} and the last statement of Lemma~\ref{lem:score}, under Assumptions~\ref{ass:1} and~\ref{ass:2}, give
\begin{equation}\label{eq:purelim}
	\plim(\hat\rho-\rho_0)=-\sigma^2\Sigma_{LL}^{-1}E [C_i(\rho_0)],\; \text{where} \; E [C_i(\rho_0)]=\frac{\kappa_T(\bar\phi)}T\begin{pmatrix}1\\p\end{pmatrix}.
\end{equation}
By Lemma~\ref{lem:score} and the law of iterated expectations, $E\left(L_i(\gamma)'Q\varepsilon_i\right)=-\sigma^2E C_i(\rho_0)$. Comparing with the linear model, we get
\begin{alignat}{2}
\frac1T E\left(L_i(\gamma)'Q\varepsilon_i\right)&=-\frac{\sigma^2}{T^2}\sum_{t=1}^T\sum_{s=1}^{t-1}\bar\phi^{\,t-1-s}\begin{pmatrix}1\\p\end{pmatrix}&&=-\frac{\sigma^2\kappa_T(\bar\phi)}{T^2}\begin{pmatrix}1\\p\end{pmatrix},\label{eq:numerator}\\	\frac1T E\left(y_{i,-1}'Q\varepsilon_i\right)&=-\frac{\sigma^2}{T^2}\sum_{t=1}^T\sum_{s=1}^{t-1}\rho_{1,0}^{\,t-1-s}&&=-\frac{\sigma^2\kappa_T(\rho_{1,0})}{T^2}.\nonumber
\end{alignat}
The second line is the numerator of \citet{nickell}. The two coincide except that $\rho_{1,0}^{\,t-1-s}$ is replaced by the average persistence $\bar\phi^{\,t-1-s}$. Of course, the threshold regressor $y_{i,t-1}d_{i,t}(\gamma)$ adds a second term as well, which is simply $p$ times the first, because $y_{i,t-1}d_{i,t}(\gamma)$ equals $y_{i,t-1}$ a fraction $p$ of the time, independently of the past.

After calculating $\Sigma_{LL}=E L_i(\gamma)'QL_i(\gamma)$, the full result is presented in the following theorem.
\begin{theorem}\label{thm:thr}
Suppose that Assumptions~\ref{ass:1} and~\ref{ass:2} hold. Let $\hat{\bar\phi}=\hat\rho_1+p\hat\rho_2$ be the estimator of the average persistence, and let
\begin{equation}\label{eq:psi}
\psi=\frac{\rho_{2,0}^2p(1-p)}{1-m_2}\left(1+\frac{1+\bar\phi}{1-\bar\phi}\cdot\frac{\E a_i^2}{\sigma^2}\right).
\end{equation}
Then
\[
\plim(\hat{\bar\phi}-\bar\phi)=\frac{B^N(\bar\phi,T)}{1+\psi\Big\{1+\dfrac{\kappa_T(\bar\phi)}{T(T-1)}B^N(\bar\phi,T)\Big\}},
\]
and
\begin{align*}
\plim(\hat\rho_2-\rho_{2,0})&=\frac{\rho_{2,0}\kappa_T(\bar\phi)}{T(T-1)}\plim(\hat{\bar\phi}-\bar\phi),\\
\plim(\hat\rho_1-\rho_{1,0})&=\Big\{1-\frac{p\rho_{2,0}\kappa_T(\bar\phi)}{T(T-1)}\Big\}\plim(\hat{\bar\phi}-\bar\phi),
\end{align*}
where
\begin{equation}
B^N(\phi,T)=-\frac{(1-\phi^2)\kappa_T(\phi)}{T^2g_T(\phi)},
\end{equation}
is the bias of the within estimator in the linear model derived by \citet{nickell}, with $g_T(\phi)=(T-1)/T-(2\phi \kappa_T(\phi))/T^2$.
\end{theorem}
Theorem~\ref{thm:thr} generalises the result of \citet{nickell} to threshold autoregressions. The closed-form expression shows that the bias in estimated average persistence is the classical Nickell bias evaluated at $\bar\phi$ scaled by a factor arising from regime switching. The biases in the individual autoregressive coefficients are proportional to the bias in estimated average persistence. To see the effect of the threshold through that term, notice that the following identity always holds (by adding and subtracting): $\rho_{2,0}y_{i,t-1}d_{i,t}(\gamma)=p\rho_{2,0}y_{i,t-1}+\rho_{2,0}(d_{i,t}(\gamma)-p)y_{i,t-1}$. Hence, the whole threshold autoregression is a linear autoregression with coefficient $\bar\phi$, plus the regime-switching component $\rho_{2,0}(d_{i,t}(\gamma)-p)y_{i,t-1}$. Under Assumption~\ref{ass:2} this component has mean zero given the past, and $\psi$ is its variance relative to that of the error (Lemma~\ref{lem:mom}). Hence $\psi$ is zero if and only if $\rho_{2,0}=0$, and it increases with the second moment of the individual effects, because the component is proportional to the level of $y_{i,t-1}$. If there is no threshold effect, $\rho_{2,0}=0$, then $\psi=0$ and $\bar\phi=\rho_{1,0}$, and Theorem~\ref{thm:thr} reduces to the result of \citet{nickell}. In terms of Proposition~\ref{prop:general}, with $k=l=0$, Theorem~\ref{thm:thr} evaluates $-\sigma^2\Sigma_{LL}^{-1}\E C_i(\rho_0)$ in closed form, which is possible due to Assumption \ref{ass:2}.

Two further implications of Theorem~\ref{thm:thr} are worth highlighting. First, holding average persistence fixed, regime switching reduces the magnitude of the Nickell bias in estimated average persistence relative to the linear model. Second, since the inconsistency of estimated average persistence is negative, the inconsistency of the estimated threshold coefficient has the opposite sign to its true value. Consequently, the within estimator attenuates the difference in persistence across regimes. In empirical applications, this may lead to an understatement of the extent of asymmetric economic adjustment.

\section{The Corrected Within estimator}\label{sec:corr}
This section develops a bias-corrected within estimator for the general model (\ref{eq:model}). As explained earlier, the inconsistency of the within estimator cannot be removed by a plug-in correction, because it depends on $\sigma^2$ and $\rho_0$, which $\hat\theta$ estimates inconsistently. The bias of the within score, however, is known exactly, as shown in
Lemma~\ref{lem:score}, whether or not the coefficients of the regressors change at the threshold. This suggests correcting the score, the numerator of the within estimator, rather than the full estimator itself, as in the fixed-$T$ panel unit root test of \citet{karaviastzavalis2019}, where only the bias of the numerator is corrected and not that of the denominator. Unlike in a unit root test, however, the bias cannot be evaluated at a known null value. We therefore evaluate it at the corrected estimate \citep{buncarree}. Throughout this section, Assumption~\ref{ass:1} is maintained and Assumption~\ref{ass:2} is not used.

Let $\tilde e_i(\theta)=Q(y_i-W_i(\gamma)\theta)$ be the vector of within residuals. The within estimator solves the normal equations $N^{-1}\sum_iW_i(\gamma)'\tilde e_i(\theta)=0$. At the true value, $\tilde e_i(\theta_0)=Qy_i-QW_i(\gamma)\theta_0=QW_i(\gamma)\theta_0-QW_i(\gamma)\theta_0+Qa_ie_T+Q\varepsilon_i=Q\varepsilon_i$,  so that the left-hand side is the numerator of the estimation error in (\ref{eq:err}):  $N^{-1}\sum_iW_i(\gamma)'Q\varepsilon_i$. By Lemma~\ref{lem:score}, this numerator converges in probability to $-\sigma^2\E C^w_i(\rho_0)$ rather than to zero, and this is the source of the Nickell bias. Following \citet{karaviastzavalis2019}, we correct the numerator only, that is, we add to the normal equations the term $\sigma^2C^w_i(\rho_0)$, averaged over $i$, which offsets the bias of the numerator exactly, for every $T$.
	
Let
\begin{equation}\label{eq:bcbasicf}	\hat\sigma_i^2(\theta)=\frac{\tilde e_i(\theta)'\tilde e_i(\theta)}{T-1},\qquad \hat\sigma^2(\theta)=\frac1N\sum_{i=1}^N\hat\sigma_i^2(\theta),\qquad \bar C_N(\rho)=\frac1N\sum_{i=1}^NC^w_i(\rho).
\end{equation}
Since $\tilde e_i(\theta_0)=Q\varepsilon_i$, Lemma~\ref{lem:score} implies that $\E(\hat\sigma_i^2(\theta_0)\mid\mathcal G_i)=\sigma^2$, so that $\hat\sigma^2(\theta_0)\to_p\sigma^2$. The corrected numerator, or corrected score, is then defined as the numerator plus the bias correction:
\begin{equation}\label{eq:bcscore}
	\bar m_N(\theta)=\frac1N\sum_{i=1}^NW_i(\gamma)'\tilde e_i(\theta)+\hat\sigma^2(\theta)\,\bar C_N(\rho).
\end{equation}
Its probability limit is
\[
m(\theta)=\plim\bar m_N(\theta)=\E\big[W_i(\gamma)'\tilde e_i(\theta)\big]+\E\big[\hat\sigma_i^2(\theta)\big]\,\E C^w_i(\rho).
\]
At the true value, $\tilde e_i(\theta_0)=Q\varepsilon_i$, so Lemma~\ref{lem:score} gives $m(\theta_0)=-\sigma^2\E C^w_i(\rho_0)+\sigma^2\E C^w_i(\rho_0)=0$, for every $T$.

\begin{definition}\label{def:cw}
	Let $\Theta\subset\mathbb R^{k+l+2}$ be a compact parameter set. The corrected within (CW) estimator is $\check\theta=(\check\rho',\check\beta')'\in\arg\min_{\theta\in\Theta}\|\bar m_N(\theta)\|$.
\end{definition}

The corrected score $\bar m_N(\theta)$ is a polynomial in $\theta$, and the estimator can be computed by Newton iterations started at the within estimate $\hat\theta$. This process is facilitated by the fact that the regressors can be concentrated out. The last $k+l$ equations, those for $\beta$, contain no correction, because the last $k+l$ elements of $C^w_i(\rho)$ are zero. For given $\rho$, they are solved by the pooled least squares coefficients
\begin{equation}
\hat\beta(\rho)=\left(\sum_{i=1}^NV_i(\gamma)'QV_i(\gamma)\right)^{-1}\sum_{i=1}^NV_i(\gamma)'Q\left(y_i-L_i(\gamma)\rho\right),
\end{equation}
and hence, we can concentrate them out. Let $\ddot y_i$ and $\ddot L_i(\gamma)$ be the residuals from the pooled regressions of $Qy_i$ and $QL_i(\gamma)$ on $QV_i(\gamma)$, and let $\ddot e_i(\rho)=\ddot y_i-\ddot L_i(\gamma)\rho$. Then $\tilde e_i(\rho,\hat\beta(\rho))=\ddot e_i(\rho)$ for every $i$. Moreover, $\sum_{i=1}^NV_i(\gamma)'\tilde e_i=0$ at $\hat\beta(\rho)$, so that $\sum_{i=1}^NL_i(\gamma)'\tilde e_i=\sum_i\ddot L_i(\gamma)'\tilde e_i$. Substituting, the formulas in \eqref{eq:bcbasicf} and the bias-corrected score in \eqref{eq:bcscore}, with $\beta$ concentrated out become
\begin{align}
\bar m^\rho_N(\rho)&=\frac1N\sum_{i=1}^N\ddot L_i(\gamma)'\ddot e_i(\rho)+\hat\sigma^2(\rho)\,\frac1N\sum_{i=1}^NC_i(\rho)=0,\\
\hat\sigma^2(\rho)&=\frac1{N(T-1)}\sum_{i=1}^N\ddot e_i(\rho)'\ddot e_i(\rho),
\end{align}
which are those of the pure model with $(Qy_i,QL_i(\gamma))$ replaced by $(\ddot y_i,\ddot L_i(\gamma))$. As long as the threshold is known, threshold regressors are therefore handled exactly like other regressors, and the estimator is computed by Newton iterations on $\rho$. If $k=0$, then $\ddot y_i=Qy_i$ and $\ddot L_i(\gamma)=QL_i(\gamma)$.

Another simplification is that the correction and its derivatives can be computed exactly, which greatly reduces computational time. Each Newton step requires $\bar m^\rho_N(\rho)$ and its Jacobian, and therefore the evaluation of $C_i(\rho)$ and $\partial C_i(\rho)/\partial\rho'$ for every unit. Evaluating $A_{i,t}(\rho)=\sum_{s=1}^{t-1}\prod_{k=s+1}^{t-1}\phi_{i,k}(\rho)$ directly requires $t-1$ products of up to $t-2$ factors, and its derivatives are sums of such products with one factor differentiated. Instead, $A_{i,t}$ is computed from the recursion $A_{i,1}=0$ and $A_{i,t+1}=1+\phi_{i,t}(\rho)A_{i,t}$. Differentiating this recursion shows that $A^{(1)}_{i,t}=\partial A_{i,t}/\partial\rho_1$ and $A^{(2)}_{i,t}=\partial A_{i,t}/\partial\rho_2$ satisfy $A^{(1)}_{i,1}=A^{(2)}_{i,1}=0$ and
\begin{align}
A^{(1)}_{i,t+1}&=A_{i,t}+\phi_{i,t}(\rho)A^{(1)}_{i,t},\\ A^{(2)}_{i,t+1}&=d_{i,t}(\gamma)A_{i,t}+\phi_{i,t}(\rho)A^{(2)}_{i,t}.
\end{align}
A single pass through $t=1,\dots,T$ for each unit therefore delivers $A_{i,t}$ and its exact derivatives, at a cost proportional to $T$. Then $C_i(\rho)=T^{-1}\sum_{t=1}^TA_{i,t}(1,d_{i,t}(\gamma))'$ and $\partial C_i(\rho)/\partial\rho'=T^{-1}\sum_{t=1}^T(1,d_{i,t}(\gamma))'(A^{(1)}_{i,t},A^{(2)}_{i,t})$. The Jacobian of $\bar m^\rho_N$ is thus available in closed form,
\[
J^\rho_N(\rho)=-\frac1N\sum_{i=1}^N\ddot L_i(\gamma)'\ddot L_i(\gamma)+\hat\sigma^2(\rho)\,\frac1N\sum_{i=1}^N\frac{\partial C_i(\rho)}{\partial\rho'}-\frac2{T-1}\left(\frac1N\sum_{i=1}^NC_i(\rho)\right)\left(\frac1N\sum_{i=1}^N\ddot e_i(\rho)'\ddot L_i(\gamma)\right),
\]
and need not be approximated by finite differences. Near the root, the Newton iterations therefore converge quadratically. The last term is the derivative of $\hat\sigma^2(\rho)$.
	
In summary, the CW estimator is computed as follows.
\begin{enumerate}
	\item Construct the regime indicators $d_{i,t}(\gamma)$ and the matrices $L_i(\gamma)$ and $V_i(\gamma)$, and compute the within estimate $\hat\theta=(\hat\rho',\hat\beta')'$.
	\item Compute $\ddot y_i$ and $\ddot L_i(\gamma)$ by the pooled regressions of $Qy_i$ and $QL_i(\gamma)$ on $QV_i(\gamma)$. This is done once.
	\item Set $\rho^{(0)}=\hat\rho$. Given $\rho^{(j)}$, compute $A_{i,t}$, $A^{(1)}_{i,t}$ and $A^{(2)}_{i,t}$ by the recursions above, and evaluate $\bar m^\rho_N(\rho^{(j)})$ and $J^\rho_N(\rho^{(j)})$.
	\item Update $\rho^{(j+1)}=\rho^{(j)}-J^\rho_N(\rho^{(j)})^{-1}\bar m^\rho_N(\rho^{(j)})$, and repeat Step 3 until $\|\rho^{(j+1)}-\rho^{(j)}\|$ falls below a tolerance such as $10^{-6}$. Call the limit $\check\rho$.
	\item Set $\check\beta=\hat\beta(\check\rho)$ and $\check\theta=(\check\rho',\check\beta')'$.
	\item Check that $\check\rho$ is the relevant root (see below).
\end{enumerate}

The corrected score equations may admit multiple roots. Since $\beta$ is concentrated out, they can arise only in $\rho$, and $\Theta$ has to be chosen so as to isolate the true root. The same problem arises in related fixed-$T$ corrections. \citet{dhaenejochmans} show that the adjusted profile score of the linear autoregression has multiple zeros, and that consistent estimates are local solutions near the within estimator. \citet{deblanderdhaene} face two solutions when inverting the probability limit of the within estimator, and select the one closest to a preliminary consistent estimate. Both ideas can be used here. We start the iterations at $\hat\rho$. Because $\bar m^\rho_N$ is a polynomial in only two parameters, it is also cheap to evaluate $\|\bar m^\rho_N(\rho)\|$ on a grid over $\Theta$. If this reveals more than one root, the one closest to a preliminary consistent estimate can be selected. Under strict exogeneity, such an estimate is provided by the first-difference GMM estimator of \citet{seoshin}, evaluated at the known threshold. Its simplest, just-identified version instruments $\Delta y_{i,t-1}$ and $\Delta(y_{i,t-1}d_{i,t}(\gamma))$ in the first-differenced model by $y_{i,t-2}$ and $y_{i,t-2}d_{i,t}(\gamma)$.

Prior information can also guide the choice of $\Theta$. In most economic applications persistence is positive and the regimes are stable, so that $\Theta$ can be restricted to, say, $0<\rho_1<1$ and $0<\rho_1+\rho_2<1$. Moreover, under Assumption~\ref{ass:2} the within estimator underestimates the average persistence, so that the consistent root satisfies $\check\rho_1+p\check\rho_2>\hat\rho_1+p\hat\rho_2$ with probability approaching one. These restrictions should be used with care, however. Theorem~\ref{thm:an} below requires $\theta_0$ to be an interior point of $\Theta$, so the bounds should not be close to plausible true values, and they rule out an explosive regime, which Assumption~\ref{ass:2} allows.

Recall that $\theta$ has dimension $k+l+2$, and let $\nabla_{\theta'}C^w_i(\rho)$ denote the $(k+l+2)\times (k+l+2)$ matrix of partial derivatives of $C^w_i(\rho)$ with respect to $\theta'$. Its only nonzero block is the upper-left $2\times2$ block $\partial C_i(\rho)/\partial\rho'$. Define
\begin{align*}
G&=\E\left(W_i(\gamma)'QW_i(\gamma)\right)-\sigma^2\E\nabla_{\theta'}C^w_i(\rho_0)-\frac{2\sigma^2}{T-1}\E C^w_i(\rho_0)\,\E C^w_i(\rho_0)',\\
\varphi_i&=W_i(\gamma)'Q\varepsilon_i+\sigma^2C^w_i(\rho_0)+\E C^w_i(\rho_0)\left(\frac{\varepsilon_i'Q\varepsilon_i}{T-1}-\sigma^2\right),\\ \Omega&=\E(\varphi_i\varphi_i').
\end{align*}
	
\begin{theorem}\label{thm:an}
Suppose that Assumption~\ref{ass:1} holds, that $\Theta$ is compact, that $\theta_0$ is an interior point of $\Theta$ and the unique zero in $\Theta$ of $m(\theta)$, and that $G$ is nonsingular. Then the following hold.
\begin{enumerate}[(a)]
\item $\check\theta\to_p\theta_0$ and
$
\sqrt N(\check\theta-\theta_0)\to_d\mathcal N(0,V)$, where $V=G^{-1}\Omega G^{-1\prime}$.

\item $\hat V=\hat G^{-1}\hat\Omega\hat G^{-1\prime}\to_pV$. Here $\hat G=-\partial\bar m_N(\check\theta)/\partial\theta'$, $\hat\Omega=N^{-1}\sum_i\hat\varphi_i\hat\varphi_i'$, and $\hat\varphi_i$ is obtained from $\varphi_i$ by replacing $\varepsilon_i$, $\rho_0$, $\sigma^2$ and $\E C^w_i(\rho_0)$ by $\tilde e_i(\check\theta)$, $\check\rho$, $\hat\sigma^2(\check\theta)$ and $\bar C_N(\check\rho)$.
\end{enumerate}
\end{theorem}

The matrix $\hat G$ is available in closed form. Differentiating $\bar m_N(\theta)$ and evaluating at $\check\theta$,
\begin{align}
\hat G&=\frac1N\sum_{i=1}^NW_i(\gamma)'QW_i(\gamma)-\begin{pmatrix}\hat\Delta&0\\0&0\end{pmatrix},\\
\hat\Delta&=\hat\sigma^2(\check\theta)\,\frac1N\sum_{i=1}^N\frac{\partial C_i(\check\rho)}{\partial\rho'}-\frac2{T-1}\Big(\frac1N\sum_iC_i(\check\rho)\Big)\Big(\frac1N\sum_{i=1}^N\tilde e_i(\check\theta)'L_i(\gamma)\Big),
\end{align}
where $\partial C_i(\check\rho)/\partial\rho'$ is computed by the derivative recursions. The correction is confined to the upper-left $2\times2$ block because the last $k+l$ elements of $C^w_i(\rho)$ are zero and because $\sum_{i=1}^NV_i(\gamma)'\tilde e_i(\check\theta)=0$ at the CW estimate.

Theorem~\ref{thm:an} shows that the CW estimator is $\sqrt N$-consistent and asymptotically normal for fixed $T$, with an asymptotic variance that can be estimated consistently. This makes standard inference available.  Hypotheses on one or several parameters, such as the absence of a threshold effect, can be tested with Wald statistics, as this section still assumes that the threshold parameter is known. None of this requires $T$ to grow.

\section{Unknown threshold and the Corrected Least Squares criterion}\label{sec:unknown}
A natural starting point is to consider minimising the norm of the corrected score jointly over $\theta$ and $\gamma$. However, the corrected score provides a set of estimating equations rather than a criterion for selecting the threshold. With $k+l+2$ equations and $k+l+3$ unknowns, the score alone cannot generally identify the threshold or distinguish between solutions associated with different candidate values of $gamma$.

Before we begin, we discuss the necessary assumptions. First, we no longer need Assumption~\ref{ass:2}. In particular, the threshold variable may be serially correlated, and it may be correlated with the fixed effects and the regressors. Its distribution may also change over time, for example because it trends, as many macroeconomic and financial threshold variables do. Because $T$ is fixed, such time variation creates no difficulty. The bias of the score in Lemma~\ref{lem:score} is known whatever the regime probabilities in each period, and a trend over a fixed number of periods does not make either regime vanish as $N$ grows. We also do not restrict the initial condition or require $y_{i,t}$ to be stationary. Throughout, parts (i), (ii) and (iii) of Assumption~\ref{ass:1} are maintained. The search set $\Gamma=[\gamma_L,\gamma_U]$ is chosen by the researcher, and is therefore compact by construction. For estimation, part (iv) of Assumption~\ref{ass:1} is replaced by the following.

\begin{assumption}\label{ass:unk}
	(i) The model has a threshold effect, $\delta_0\neq0$, and the threshold $\gamma_0$ is unknown and an interior point of $\Gamma$.
	(ii) Each $z_{i,t}$ has a continuous distribution function.
\end{assumption}
	
Part (ii) rules out dummy and discrete threshold variables, as is standard in threshold regression. It ensures that a small change in $\gamma$ moves only a small fraction of the observations from one regime to the other. In practice, $\Gamma$ is usually set between the 5th and 95th percentiles of the pooled $z_{i,t}$ \citep{hansen1999}.

Since $\gamma$ is now a parameter, it is instructive to make dependence on it explicit. For any $\gamma$, $d_{i,t}(\gamma)$, $L_i(\gamma)$, $V_i(\gamma)$ and $W_i(\gamma)$ are defined as in Section~\ref{sec:model}. For given values $\bar\rho$ and $\bar\gamma$, let $A_{i,t}(\bar\rho;\bar\gamma)$ be computed from the recursion $A_{i,1}=0$, $A_{i,t+1}=1+(\bar\rho_1+\bar\rho_2d_{i,t}(\bar\gamma))A_{i,t}$, and let
\begin{equation}\label{eq:Cgen}
C_i(\bar\rho,\bar\gamma;\gamma)=\frac1T\sum_{t=1}^TA_{i,t}(\bar\rho;\bar\gamma)\begin{pmatrix}1\\d_{i,t}(\gamma)\end{pmatrix},\qquad C^w_i(\bar\rho,\bar\gamma;\gamma)=\begin{pmatrix}C_i(\bar\rho,\bar\gamma;\gamma)\\0_{k+l}\end{pmatrix}.
\end{equation}
The two threshold arguments in (\ref{eq:Cgen}) play different roles, and it is important to keep them apart. Recall from Section~\ref{sec:bias} that $A_{i,t}$ measures the total effect of past shocks on $y_{i,t-1}$, and that this effect is what makes $y_{i,t-1}$ correlated with the demeaned error. How past shocks propagate depends on the regimes that actually generated the data. The first pair of arguments, $(\bar\rho,\bar\gamma)$, therefore describes the regime path along which shocks propagate, and enters only through $A_{i,t}(\bar\rho;\bar\gamma)$. The last argument, $\gamma$, describes the regressor $y_{i,t-1}d_{i,t}(\gamma)$ to which the correction is attached, and enters only through the weights $d_{i,t}(\gamma)$. When the threshold is known, the two coincide, and the correction of Section~\ref{sec:corr} is $C^w_i(\rho,\gamma;\gamma)$. When it is unknown, they must be separated. In Lemma~\ref{lem:ssr} below, the bias of the score attached to the regressors defined by a candidate threshold $\gamma$ is $-\sigma^2C^w_i(\rho_0,\gamma_0;\gamma)$: the shocks propagate along the true regimes, whatever the value of $\gamma$ used to define the regressors. In Section~\ref{sec:cls}, the true values $(\rho_0,\gamma_0)$ are replaced by preliminary estimates $(\tilde\rho,\tilde\gamma)$, which are held fixed while $\gamma$ varies over the grid.

\subsection{Estimating the threshold by corrected least squares}\label{sec:cls}

We write $\bar m_N(\theta;\gamma)$ for the corrected score (\ref{eq:bcscore}) and also $m(\theta;\gamma)=\plim\bar m_N(\theta;\gamma)$, and $\check\theta(\gamma)=(\check\rho(\gamma)',\check\beta(\gamma)')'$ for the corresponding corrected within (CW) estimator. Similarly, $G(\gamma)$, $\varphi_i(\gamma)$ and $\Omega(\gamma)=\E(\varphi_i(\gamma)\varphi_i(\gamma)')$ denote the quantities of Section~\ref{sec:corr} with the regimes defined by $d_{i,t}(\gamma)$, and $\hat G(\gamma)$, $\hat\varphi_i(\gamma)$ and $\hat V(\gamma)$ their estimators from Theorem~\ref{thm:an}(b), evaluated at $\check\theta(\gamma)$. Finally, let $\check\delta(\gamma)$ be the subvector of $\check\theta(\gamma)$ that corresponds to the threshold coefficients $\delta=(\rho_2,\beta_2')'$. For a matrix with $k+l+2$ rows, a subscript $\delta$ denotes the $1+l$ rows that correspond to $\delta$, and $\hat V_{\delta\delta}(\gamma)$ denotes the $(1+l)\times(1+l)$ block of $\hat V(\gamma)$ that corresponds to $\delta$.

Proceeding now to estimation, a natural first idea would be to minimise the norm of the corrected score jointly over $\theta$ and $\gamma$, however, this does not work. The corrected score is not a criterion to be minimised, but a set of equations to be solved for unknowns. Indeed, there are $k+l+2$ equations, but with $\gamma$ there are now $k+l+3$ unknowns in total, in $(\theta,\gamma)$, and hence there are infinitely many solutions which cannot be ranked.

A tempting alternative would be to apply Hansen's (1999) methodology of minimising the SSR over a grid, directly to the uncorrected estimator, as it has been shown in the literature that sometimes inconsistent estimators can still lead to consistent estimation of change points. \citet{boldeagandrepper} show that breaks can be estimated without even removing the unobserved fixed effects in static panel data models with structural breaks. However, their argument requires the inconsistent estimator to converge to a pseudo-true value that is constant within each regime, and hence different regimes can be identified by differences in these values. In a dynamic model this is not the case. By Lemma~\ref{lem:score}, the bias of the within score for observation $(i,t)$ is $-\sigma^2A_{i,t}(\rho_0)/T$, which depends on $t$ and on the past regimes of unit $i$. Hence, for fixed $T$, the within sum of squared residuals need not be minimised at $\gamma_0$. \citet{boldeagandrepper} exclude lagged dependent variables for a similar reason.

The following lemma presents the problem mathematically.
\begin{lemma}\label{lem:ssr}
Suppose that parts (i), (ii) and (iii) of Assumption~\ref{ass:1} hold, and that the data are generated by (\ref{eq:model}) with parameters $\theta_0$ and threshold $\gamma_0$. Then, for every $\theta$ and every $\gamma$,
\begin{equation}\label{eq:ssrdecomp}
\E\|Q(y_i-W_i(\gamma)\theta)\|^2=c_0+\E\|Q(W_i(\gamma)\theta-W_i(\gamma_0)\theta_0)\|^2+2\sigma^2\,\E\big[C^w_i(\rho_0,\gamma_0;\gamma)\big]'\theta,
\end{equation}
where $c_0=(T-1)\sigma^2-2\sigma^2\E[C^w_i(\rho_0,\gamma_0;\gamma_0)]'\theta_0$, does not depend on $(\theta,\gamma)$.
\end{lemma}

The proof is straightforward: Since $Qy_i=QW_i(\gamma_0)\theta_0+Q\varepsilon_i$, we have $Q(y_i-W_i(\gamma)\theta)=Q\varepsilon_i-Q(W_i(\gamma)\theta-W_i(\gamma_0)\theta_0)$. Squaring leads to $\|Q(y_i-W_i(\gamma)\theta)\|^2=\varepsilon_i'Q\varepsilon_i-2\big(W_i(\gamma)\theta-W_i(\gamma_0)\theta_0\big)'Q\varepsilon_i+\|Q(W_i(\gamma)\theta-W_i(\gamma_0)\theta_0)\|^2$, which gives the result after  taking expectations and using the results of Lemma~\ref{lem:score}.

Lemma~\ref{lem:ssr} requires only strict exogeneity, and it holds exactly for every $T$. The left-hand side is the probability limit of the within SSR, divided by $N$. The second term on the right is the criterion of a static panel. It is zero at $(\theta_0,\gamma_0)$ and positive elsewhere, and it is this term that identifies the threshold in \citet{hansen1999}. The third term is the Nickell bias of the score. Because it is linear in $\theta$, it shifts the least squares estimates away from $\theta_0$, which is the Nickell bias of the within estimator. Its dependence on $\gamma$ through $d_{i,t}(\gamma)$, also distorts the shape of the least squares criterion, so that the within SSR need not be minimised at $\gamma_0$. The magnitude of this distortion depends on the properties of the threshold variable. In our simulations the effect is small when the threshold variable is stationary, and substantial when the regime probabilities change over time, for example because the threshold variable trends (Section~\ref{sec:num}). We do not rely on the effect being small, and always correct the criterion.

The lemma also reveals how to correct this distortion. The third term in (\ref{eq:ssrdecomp}) is known up to $\rho_0$, $\gamma_0$ and $\sigma^2$, and subtracting it leaves exactly the criterion of a static panel. With preliminary estimates of these quantities, and given that $c_0$ does not depend on $\theta$ and $\gamma$ and hence does not affect the minimisation, the criterion can be corrected. Let $\tilde\gamma$ be a preliminary consistent estimator of $\gamma_0$. Section~\ref{sec:practice} below discusses how to obtain one. Let also $\tilde\rho=\check\rho(\tilde\gamma)$ and $\tilde\sigma^2=\hat\sigma^2(\check\theta(\tilde\gamma);\tilde\gamma)$ be the CW estimates of $\rho$ and $\sigma^2$ at $\tilde\gamma$. Following Lemma~\ref{lem:ssr}, we define the corrected least squares (CLS) criterion
\begin{equation}\label{eq:cls}	S_N(\theta,\gamma)=\frac1N\sum_{i=1}^N\|Q(y_i-W_i(\gamma)\theta)\|^2-2\tilde\sigma^2\,\frac1N\sum_{i=1}^NC^w_i(\tilde\rho,\tilde\gamma;\gamma)'\theta .
\end{equation}
In the above, the first term is the within SSR while the  second subtracts an estimate of the Nickell bias multiplied by $\theta$. Note that the preliminary estimates enter only through the regime path along which shocks propagate, $A_{i,t}(\tilde\rho;\tilde\gamma)$, which is computed once. The candidate threshold $\gamma$ enters, as in the within SSR, through the regressors.

For fixed $\gamma$, the criterion is quadratic in $\theta$, so its minimiser is available in closed form:
\begin{equation}\label{eq:clstheta}
\hat\theta(\gamma)=\Big(\sum_{i=1}^NW_i(\gamma)'QW_i(\gamma)\Big)^{-1}\Big(\sum_{i=1}^NW_i(\gamma)'Qy_i+\tilde\sigma^2\sum_{i=1}^NC^w_i(\tilde\rho,\tilde\gamma;\gamma)\Big).
\end{equation}
This is the within estimator plus a correction for its Nickell bias, that is, the plug-in correction discussed in Section~\ref{sec:bias} based on the numerator correction of \cite{karaviastzavalis2019}. There it could not be used, because the within estimates of $\rho_0$ and $\sigma^2$ are inconsistent. Here the correction is evaluated at the CW estimates at $\tilde\gamma$, which are consistent. Because they serve only to locate the threshold, and $\hat\gamma$ converges at rate $N$, they do not affect the distribution of the final estimates of the slope coefficients, which are computed by CW at $\hat\gamma$ (Remark~\ref{rem:plugin}). Substituting (\ref{eq:clstheta}) into (\ref{eq:cls}) gives the profiled criterion
\begin{equation}\label{eq:clsprofile}
S_N(\gamma)=\frac1N\sum_{i=1}^Ny_i'Qy_i-b_N(\gamma)'\hat\Sigma_W(\gamma)^{-1}b_N(\gamma),
\end{equation}
where the two new quantities are defined as $\hat\Sigma_W(\gamma)=N^{-1}\sum_{i=1}^NW_i(\gamma)'QW_i(\gamma)$ and $b_N(\gamma)=N^{-1}\sum_{i=1}^NW_i(\gamma)'Qy_i+\tilde\sigma^2N^{-1}\sum_{i=1}^NC^w_i(\tilde\rho,\tilde\gamma;\gamma)$. The CLS estimator of the threshold is
\begin{equation}
\hat\gamma=\arg\min_{\gamma\in\Gamma}S_N(\gamma).
\end{equation}
As in \citet{hansen1999}, $S_N(\gamma)$ changes only when $\gamma$ crosses an observed value of $z_{i,t}$, so the minimisation is over these values, or over a fine grid of their quantiles; \cite{hansen1999} suggests a grid of $400$ points.

The rationale for the CLS criterion is that, if the preliminary estimates were equal to the true parameter values, Lemma~\ref{lem:ssr} would give $\E S_N(\theta,\gamma)=c_0+\E\|Q(W_i(\gamma)\theta-W_i(\gamma_0)\theta_0)\|^2$. Minimising over $\theta$, the population counterpart of $S_N(\gamma)$ is $c_0+D(\gamma)$, where
\begin{equation}
	D(\gamma)=\min_\theta\E\|Q(W_i(\gamma)\theta-W_i(\gamma_0)\theta_0)\|^2
\end{equation}
is the population criterion of a static panel with the same regressors and no error. It is zero at $\gamma_0$, and the threshold is identified if it is positive elsewhere, as in \citet{hansen1999}.

For the asymptotic theory, we will need the following assumption:
\begin{assumption}\label{ass:cls}
(i) $\E(W_i(\gamma)'QW_i(\gamma))$ is nonsingular for every $\gamma\in\Gamma$, and each $z_{i,t}$ has a density that is bounded on $\Gamma$.
(ii) $D(\gamma)>0$ for every $\gamma\in\Gamma$ with $\gamma\neq\gamma_0$. Moreover, there are a constant $C>0$ and a neighbourhood $\mathcal B$ of $\gamma_0$ such that $D(\gamma)\ge C|\gamma-\gamma_0|$ for $\gamma\in\mathcal B$.
(iii) There is a preliminary consistent estimator $\tilde\gamma\to_p\gamma_0$.
\end{assumption}

Part (i) is a standard regularity condition. Part (ii) is the identification condition of static threshold regression, stated in terms of $D(\gamma)$ because this form is easiest to interpret. The first half says that no other threshold in $\Gamma$ reproduces the systematic part of the model equally well. The second half says that $D(\gamma)$ has a kink at $\gamma_0$. This holds in typical cases if the threshold effect is nonzero, if $z_{i,t}$ has a density that is positive and continuous at $\gamma_0$, and if the variables whose coefficients switch, $y_{i,t-1}$ and $h_{i,t}$, are not degenerate when $z_{i,t}$ is close to $\gamma_0$ \citep{hansen1999,hansen2000}. Part (iii) is a high-level condition. Any rate of convergence suffices, and Section~\ref{sec:practice} discusses how to obtain such an estimator.

\begin{proposition}\label{prop:cls}
Suppose that parts (i), (ii) and (iii) of Assumption~\ref{ass:1}, and Assumptions~\ref{ass:unk} and~\ref{ass:cls}, hold. Suppose further that $\Theta$ is compact, that $\theta_0$ is an interior point of $\Theta$ and the unique zero in $\Theta$ of $m(\theta;\gamma_0)$, and that $G(\gamma_0)$ is nonsingular. Then
\begin{enumerate}[(i)]
\item $\hat\gamma-\gamma_0=O_p(N^{-1}),$
\item $\sqrt N\big(\check\theta(\hat\gamma)-\theta_0\big)\to_d\mathcal N(0,V),$
\end{enumerate}
where $V=G(\gamma_0)^{-1}\Omega(\gamma_0)G(\gamma_0)^{-1\prime}$ is the asymptotic variance of the CW estimator when the threshold is known.
\end{proposition}

Proposition~\ref{prop:cls} does not require Assumption~\ref{ass:2}. Nor does it require the threshold variable to be stationary. That assumption, including the stability condition $m_2<1$ and the stationary initial condition, was used only in Section~\ref{sec:bias} to evaluate the denominator $\Sigma_{LL}$ and the expectation $\E C_i(\rho_0)$ in closed form. The corrected estimator uses only the bias of the score, which by Lemma~\ref{lem:score} is known exactly under strict exogeneity, whatever the initial condition and the persistence of the process, while the denominator is replaced by its sample counterpart. Because $T$ is fixed, the moments of $y_{i,t}$ are finite by Assumption~\ref{ass:1}(iii), and the persistence of the process matters only through the nonsingularity of $G(\gamma_0)$.

\begin{remark}[Why preliminary estimates are used for the threshold but not for the slope coefficients]\label{rem:plugin}
The estimator (\ref{eq:clstheta}) is the within estimator plus a correction for its Nickell bias, computed from preliminary estimates, that is, the plug-in correction discussed in Section~\ref{sec:bias}. This raises a natural question: if consistent preliminary estimates are available, why not use the same plug-in correction for the slope coefficients rather than solve the corrected score equations as in Section~\ref{sec:corr}? The answer is that the two uses of preliminary estimates are very different.
	
For the slope coefficients, a plug-in correction inherits the sampling variability of the preliminary estimates. With a known threshold and consistent preliminary estimates $(\tilde\rho,\tilde\sigma^2)$, from the first-order expansion, the plug-in estimator $\hat\theta(\gamma_0)$ satisfies
\begin{align*}
\sqrt N\big(\hat\theta(\gamma_0)-\theta_0\big)&=\Sigma_W^{-1}\Big\{\frac1{\sqrt N}\sum_{i=1}^N\big(W_i'Q\varepsilon_i+\sigma^2C^w_i(\rho_0)\big)\\
&+\E C^w_i(\rho_0)\,\sqrt N(\tilde\sigma^2-\sigma^2)+\sigma^2\,\E\nabla_{\rho'}C^w_i(\rho_0)\,\sqrt N(\tilde\rho-\rho_0)\Big\}+o_p(1),
\end{align*}
where $W_i=W_i(\gamma_0)$. The last two terms are of the same order as the first, so the distribution of the plug-in estimator depends on that of the preliminary estimates. With a known threshold, consistent estimates of $\rho$ are typically obtained by instrumental variables, or by likelihood methods that require assumptions on the initial condition. A plug-in correction would therefore inherit the weaknesses that the corrected estimator is meant to avoid, including weak instruments when the series are persistent. The CW estimator avoids this, because the correction is evaluated at the corrected estimate itself, and no preliminary estimate is needed. Indeed, if the plug-in correction is iterated, with $\tilde\rho$ and $\tilde\sigma^2$ recomputed at each step until convergence, the resulting estimator is the CW estimator. The Newton iterations of Section~\ref{sec:corr} are simply a fast way of finding this limit, and they can be started at the inconsistent within estimate.
		
For the threshold, by contrast, the preliminary estimates only need to be consistent. Because the CLS criterion has a kink at $\gamma_0$, $\hat\gamma$ converges at rate $N$ whatever the rate of convergence of $\tilde\gamma$, and by Proposition~\ref{prop:cls} the final CW estimator at $\hat\gamma$ has the same distribution as if $\gamma_0$ were known. The sampling variability of the preliminary estimates therefore has no effect on inference on $\theta$. This is also why the final estimates are computed by CW at $\hat\gamma$, rather than taken from (\ref{eq:clstheta}).
\end{remark}

\subsection{Confidence intervals for the threshold}\label{sec:ci}
For a threshold effect of fixed size, the limiting distribution of $N(\hat\gamma-\gamma_0)$ is nonstandard and depends on the whole conditional distribution of the data near $\gamma_0$ \citep{chan}, so that it cannot be used to construct confidence intervals in practice. \citet{hansen2000} shows that the distribution simplifies considerably if the threshold effect is small relative to the sample size. This approximation reflects the practical experience that thresholds are hard to locate precisely when the change in the coefficients is modest. We follow the same approach. Let $w^s_{i,t}=(y_{i,t-1},h_{i,t}')'$ collect the variables whose coefficients switch, so that the threshold part of (\ref{eq:model}) is $\delta'w^s_{i,t}d_{i,t}(\gamma)$, and let $a_t=\sum_{j=0}^{t-2}\rho_{1,0}^j$.

\begin{assumption}\label{ass:shrink}
	(i) $\delta=\delta_N=cN^{-\alpha}$, where $c=(c_\rho,c_\beta')'\neq0$ and $0<\alpha<1/2$, and $\gamma_0$ is an interior point of $\Gamma$.
	(ii) Each $z_{i,t}$ has a density $f_t$ that is continuous at $\gamma_0$, with $f_t(\gamma_0)>0$ for at least one $t$. For $s\neq t$, the pair $(z_{i,s},z_{i,t})$ has a joint density that is bounded in a neighbourhood of $(\gamma_0,\gamma_0)$.
	(iii) Let $u_{i,t}=c'w^s_{i,t}\tilde\varepsilon_{i,t}+\sigma^2c_\rho a_t/T$. The conditional moments $\E(\|w^s_{i,t}\|^4\mid z_{i,t}=\gamma)$ and $\E(u_{i,t}^4\mid z_{i,t}=\gamma)$ are bounded for $\gamma$ near $\gamma_0$, and
	\[
	M_1=\Big(1-\frac1T\Big)\sum_{t=1}^Tf_t(\gamma_0)\,\E\big[(c'w^s_{i,t})^2\mid z_{i,t}=\gamma_0\big],\qquad
	M_2=\sum_{t=1}^Tf_t(\gamma_0)\,\E\big[u_{i,t}^2\mid z_{i,t}=\gamma_0\big]
	\]
	exist as limits as $N\to\infty$ and are positive.
	(iv) Assumption~\ref{ass:cls} holds, with $\delta_0$ replaced by $c$ in the definition of $D(\gamma)$.
\end{assumption}

Part (i) replaces Assumption~\ref{ass:unk}(i): the threshold effect shrinks with $N$, but more slowly than $N^{-1/2}$, so that it remains detectable. Part (ii) allows the threshold variable to be serially correlated, but rules out threshold variables that are (nearly) constant over time. It ensures that, in the small neighbourhoods of $\gamma_0$ that matter for the limiting distribution, at most one period of each unit is assigned to the wrong regime. In part (iii), $M_1$ measures the curvature of the criterion at $\gamma_0$, and $M_2$ the variance of its fluctuations. The term $\sigma^2c_\rho a_t/T$ in $u_{i,t}$ comes from the correction in the CLS criterion, and it ensures that $u_{i,t}$ has conditional mean zero (Lemma~\ref{lem:score}).

For $\gamma\in\Gamma$, define the likelihood ratio-type statistic
\[
LR_N(\gamma)=\frac{N\big(S_N(\gamma)-S_N(\hat\gamma)\big)}{\hat\sigma^2},
\]
where $\hat\sigma^2=\hat\sigma^2(\check\theta(\hat\gamma);\hat\gamma)$, and let $\xi$ denote a random variable with distribution function $\Pr(\xi\le x)=(1-e^{-x/2})^2$, $x\ge0$.

\begin{proposition}\label{prop:shrink}
Suppose that parts (i), (ii) and (iii) of Assumption~\ref{ass:1}, Assumption~\ref{ass:unk}(ii) and Assumption~\ref{ass:shrink} hold. Suppose further that $\Theta$ is compact, and that, in the limiting model with $\delta=0$, $\theta_0$ is an interior point of $\Theta$ and the unique zero in $\Theta$ of $m(\theta;\gamma_0)$, and $G(\gamma_0)$ is nonsingular. Then:
\begin{enumerate}
	\item[(a)] $N^{1-2\alpha}(\hat\gamma-\gamma_0)\to_d\omega\,\arg\max_{r\in\mathbb R}\big\{-\tfrac12|r|+W(r)\big\}$, where $W$ is a two-sided Brownian motion and $\omega=M_2/M_1^2$;
	\item[(b)] $LR_N(\gamma_0)\to_d\eta^2\xi$, where $\eta^2=M_2/(\sigma^2M_1)$.
	\end{enumerate}
\end{proposition}

In a static panel with homoskedastic errors, $u_{i,t}=c'w^s_{i,t}\tilde\varepsilon_{i,t}$ with $\E(u_{i,t}^2\mid z_{i,t})=\sigma^2(1-1/T)\E[(c'w^s_{i,t})^2\mid z_{i,t}]$, so that $\eta^2=1$ and part (b) reduces to the result of \citet{hansen1999}. In a dynamic panel this is no longer the case, even with homoskedastic errors, because $y_{i,t-1}$ is correlated with the demeaned error $\tilde\varepsilon_{i,t}$. The scale $\eta^2$ must therefore be estimated. Since $\eta^2$ does not depend on the scale of $c$, it can be estimated by
\[
\hat\eta^2=\frac{\sum_{i,t}K_h(z_{i,t}-\hat\gamma)\,\hat u_{i,t}^2}{\hat\sigma^2(1-T^{-1})\sum_{i,t}K_h(z_{i,t}-\hat\gamma)\,(\check\delta'w^s_{i,t})^2},\qquad
\hat u_{i,t}=\check\delta'w^s_{i,t}\,\tilde e_{i,t}+\frac{\hat\sigma^2}T\,\check\rho_2A_{i,t}(\check\rho;\hat\gamma),
\]
where $\check\theta=\check\theta(\hat\gamma)$, $\tilde e_{i,t}=\tilde e_{i,t}(\check\theta;\hat\gamma)$, and $K_h(x)=h^{-1}K(x/h)$ for a kernel $K$, such as the Epanechnikov kernel, and a bandwidth $h\to0$ with $Nh\to\infty$. Following \citet{hansen2000}, an asymptotic $100(1-a)\%$ confidence interval for $\gamma_0$ is the set of values of $\gamma$ in the grid for which
\[
LR_N(\gamma)\le\hat\eta^2c_{1-a},\qquad c_{1-a}=-2\log\big(1-\sqrt{1-a}\big).
\]
The critical values are $c_{0.90}=5.94$, $c_{0.95}=7.35$ and $c_{0.99}=10.59$. The interval need not be connected, and it is obtained at no extra cost, since $S_N(\gamma)$ has already been computed for every $\gamma$ in the grid.

\subsection{Testing for a threshold effect}\label{sec:suptest}
The preceding sections assume that a threshold effect exists. We now develop a formal test of the null hypothesis of no threshold effect. The null hypothesis of no threshold effect is $H_0:\delta=0$, under which the data do not depend on the regimes and hence the threshold parameter is not identified. This is a non-standard hypothesis testing problem. The literature \citep{davies,andrews1993,hansen1996} suggests computing the CW estimator at every $\gamma\in\Gamma$ and basing the test on the largest Wald statistic, as this would be the point with the most evidence against the null. The test statistic is
\begin{equation}\label{eq:supW}
\mathcal W_N=\sup_{\gamma\in\Gamma}W_N(\gamma),\; \text{where} \;
W_N(\gamma)=N\,\check\delta(\gamma)'\hat V_{\delta\delta}(\gamma)^{-1}\check\delta(\gamma).
\end{equation}
For each fixed $\gamma$, $W_N(\gamma)$ is asymptotically $\chi^2_{1+l}$ under $H_0$. The supremum is not, and its null distribution depends on the correlation of $W_N(\gamma)$ across values of $\gamma$. We therefore compute $p$-values by the multiplier bootstrap of \citet{hansen1996}. Let $\xi_1,\dots,\xi_N$ be i.i.d.\ $\mathcal N(0,1)$ and independent of the data, and let
\begin{equation}\label{eq:wstar}
W^*_N(\gamma)=\Big\|\hat V_{\delta\delta}(\gamma)^{-1/2}\big[\hat G(\gamma)^{-1}\big]_\delta\frac1{\sqrt N}\sum_{i=1}^N\xi_i\hat\varphi_i(\gamma)\Big\|^2,\qquad
\mathcal W^*_N=\sup_{\gamma\in\Gamma}W^*_N(\gamma).
\end{equation}
The bootstrap $p$-value is $\hat p_N=\Pr^*(\mathcal W^*_N>\mathcal W_N)$, where $\Pr^*$ denotes probability conditional on the data. In practice it is approximated by the fraction of $B$ independent draws of $(\xi_1,\dots,\xi_N)$, for example $B=199$, for which $\mathcal W^*_N>\mathcal W_N$. The same draw is used for every $\gamma$, and no re-estimation is required.

\subsection{Practical implementation}\label{sec:practice}
The theory requires a consistent preliminary estimate $\tilde\gamma$, but not a particular rate of convergence. A formally consistent estimate can be obtained from the first-difference GMM estimator of \citet{seoshin}, evaluated over $\Gamma$. Its instruments should include functions of the strictly exogenous threshold variable, because lagged levels of $y_{i,t}$ alone do not identify the threshold when the regimes are independent of the past. In practice, we recommend a simpler route: start from the minimiser $\hat\gamma_{\rm W}$ of the within sum of squared residuals, as in \citet{hansen1999}, and iterate the correction until the estimate no longer changes. The true threshold is a fixed point of these iterations in large samples, and in our simulations they recover the threshold even when $\hat\gamma_{\rm W}$ is badly biased (Section~\ref{sec:num}). We do not prove that the iterations converge in general; when this is a concern, the GMM estimate can be used as the starting value. In summary, we suggest the following procedure.
\begin{enumerate}
	\item Choose the grid $\Gamma$, for example the observed values of $z_{i,t}$ between the 5th and 95th percentiles of the pooled sample.
	\item Test for a threshold effect as described in Section~\ref{sec:suptest}, computing the statistic between the 5th and 95th percentiles of the pooled $z_{i,t}$. If the test does not reject, estimate the model without threshold terms by the CW estimator of Section~\ref{sec:corr}, and stop. This is the linear model with the original Nickell bias, which is a special case of our results.
	\item Compute $\hat\gamma_{\rm W}$, the minimiser over $\Gamma$ of the within sum of squared residuals, as in \citet{hansen1999}, and set $\tilde\gamma=\hat\gamma_{\rm W}$.
	\item Compute $\tilde\rho=\check\rho(\tilde\gamma)$ and $\tilde\sigma^2=\hat\sigma^2(\check\theta(\tilde\gamma);\tilde\gamma)$, and compute $A_{i,t}(\tilde\rho;\tilde\gamma)$ by the recursion of Section~\ref{sec:bias}.
	\item For each $\gamma\in\Gamma$, compute $S_N(\gamma)$ in (\ref{eq:clsprofile}), and let $\hat\gamma$ be its minimiser. If $\hat\gamma\neq\tilde\gamma$, set $\tilde\gamma=\hat\gamma$ and return to Step~4.
	\item Compute the CW estimator $\check\theta(\hat\gamma)$ by the algorithm of Section~\ref{sec:corr}, with standard errors from Theorem~\ref{thm:an}(b), and carry out Wald tests as with a known threshold. Compute a confidence interval for $\gamma_0$ as described in Section~\ref{sec:ci}.
\end{enumerate}
A large difference between $\hat\gamma_{\rm W}$ and $\hat\gamma$ indicates that the Nickell bias distorts the within criterion, for example because the regime probabilities change over time. We also recommend plotting $S_N(\gamma)$ against $\gamma$. A clear V-shaped minimum supports the identification condition in Assumption~\ref{ass:cls}(ii), whereas a flat criterion indicates that the threshold effect is weak, in which case $\hat\gamma$ should be interpreted with caution.

\section{Monte Carlo simulations}\label{sec:num}
\providecommand{\tbc}[1]{\textbf{[#1]}}

This section examines the finite-sample performance of the CW estimator, the corrected least squares (CLS) estimator of the threshold and its confidence interval, and the sup-Wald test of linearity. As a benchmark that does not require a closed-form expression for the bias, we use the half-panel jackknife (HPJ) of \citet{dhaenejochmansspj}.

For a block $\mathcal T=\{s+1,\dots,s+\tau\}\subseteq\{1,\dots,T\}$ of $\tau\ge2$ consecutive periods, let $W_i^{\mathcal T}(\gamma)$ and $y_i^{\mathcal T}$ be formed by the rows $t\in\mathcal T$ of $W_i(\gamma)$ and $y_i$, and let $Q_\tau=I_\tau-\tau^{-1}e_\tau e_\tau'$. The within estimator computed from the block, with $y_{i,s}$ as initial observation, is
\[
\hat\theta_{\mathcal T}=\hat S_{\mathcal T}^{-1}\sum_{i=1}^NW_i^{\mathcal T}(\gamma)'Q_\tau y_i^{\mathcal T},\qquad \hat S_{\mathcal T}=\sum_{i=1}^NW_i^{\mathcal T}(\gamma)'Q_\tau W_i^{\mathcal T}(\gamma).
\]
Let $T\ge4$, $T_1=\lfloor T/2\rfloor$ and $T_2=T-T_1$. If $T$ is even, the half-panels are $\mathcal T_1=\{1,\dots,T_1\}$ and $\mathcal T_2=\{T_1+1,\dots,T\}$, and $K=2$. If $T$ is odd, both orderings are used: $\mathcal T_1=\{1,\dots,T_1\}$, $\mathcal T_2=\{T_1+1,\dots,T\}$, $\mathcal T_3=\{1,\dots,T_2\}$, $\mathcal T_4=\{T_2+1,\dots,T\}$, and $K=4$. The HPJ estimator is
\[
\tilde\theta=2\hat\theta-\frac1K\sum_{k=1}^K\hat\theta_{\mathcal T_k}.
\]
Its variance is estimated by $\tilde V=\sum_{i=1}^N\tilde\psi_i\tilde\psi_i'$, where
\[
\tilde\psi_i=2\hat S^{-1}W_i(\gamma)'Q\hat e_i-\frac1K\sum_{k=1}^K\hat S_{\mathcal T_k}^{-1}W_i^{\mathcal T_k}(\gamma)'Q_{\tau_k}\hat e_i^{\mathcal T_k}.
\]
Here $\hat S=\sum_iW_i(\gamma)'QW_i(\gamma)$, $\tau_k$ is the length of $\mathcal T_k$, and $\hat e_i$ and $\hat e_i^{\mathcal T_k}$ are the within residuals of the full panel and of block $\mathcal T_k$. When the threshold is estimated, all of these quantities are computed with the regimes $d_{i,t}(\hat\gamma)$.

The data are generated from
\begin{align}
y_{i,t}&=a_i+\big(\rho_{1,0}+\rho_{2,0}d_{i,t}(\gamma_0)\big)y_{i,t-1}+\big(\beta_{1,0}+\beta_{2,0}d_{i,t}(\gamma_0)\big)z_{i,t}+\varepsilon_{i,t},\\
d_{i,t}(\gamma_0)&=\mathbb I\{z_{i,t}>\gamma_0\}.
\end{align}
Throughout, $a_i\sim\mathcal N(0,1)$, $\varepsilon_{i,t}\sim\mathcal N(0,1)$ independently over $i$ and $t$, $\rho_{1,0}=0.3$ and $\rho_{2,0}=0.4$. The process is started at $y_{i,-100}=0$, and the first 100 observations are discarded. We consider four designs.
\begin{description}
\item[D1 (baseline).] $z_{i,t}\sim\mathcal N(0,1)$, independently of everything else, $\gamma_0=0$, and $\beta_{1,0}=\beta_{2,0}=0$. Assumptions~\ref{ass:1} and~\ref{ass:2} hold, with $p=1/2$ and $\bar\phi=0.5$.
\item[D2 (dependent threshold variable).] As D1, but $z_{i,t}=0.5a_i+\zeta_{i,t}$, where $\zeta_{i,t}$ is a stationary Gaussian AR(1) process with coefficient $0.5$ and unit variance. The threshold variable is serially correlated and correlated with the fixed effects. Assumption~\ref{ass:1} holds, but Assumption~\ref{ass:2} does not.
\item[D3 (threshold variable as regressor).] As D2, but the threshold variable also enters the model as a regressor whose coefficient changes at the threshold, as is common in applied work. Thus $x_{i,t}=h_{i,t}=z_{i,t}$, $k=l=1$, $\beta_{1,0}=1$, $\beta_{2,0}=0.5$ and $\gamma_0=0.5$. Then $\theta_0=(0.3,0.4,1,0.5)'$, $\delta_0=(0.4,0.5)'$ and $\Pr(z_{i,t}>\gamma_0)\approx0.33$. Since $\gamma_0\neq0$, both components of $\delta_0'w^s_{i,t}=\rho_{2,0}y_{i,t-1}+\beta_{2,0}z_{i,t}$ jump at the threshold.
\item[D4 (trending threshold variable).] As D2, but $z_{i,t}=\mu_t+0.5a_i+\zeta_{i,t}$. The mean $\mu_t$ increases linearly from $-1$ at $t=1$ to $1$ at $t=T$, and $\mu_t=-1$ for $t\le0$. The threshold variable is strictly exogenous, so Assumption~\ref{ass:1} holds, but it is not stationary. This design illustrates that the threshold variable need not be stationary, and it is the case in which we expect the correction of the within criterion to matter most (Lemma~\ref{lem:ssr}).
\end{description}
We consider $N\in\{100,1000\}$ and $T\in\{5,10,20\}$. Results are based on $2{,}000$ replications.

We minimise over a grid of 200 equally spaced quantiles in the interval $\Gamma=[q_{0.05},q_{0.95}]$, where $q_a$ denotes the $a$-quantile of the pooled $z_{i,t}$. We compare two estimators of $\gamma_0$. First, the minimiser $\hat\gamma_{\rm W}$ of the within sum of squared residuals \citep{hansen1999}. Its confidence interval is $\{\gamma:LR^{\rm W}_N(\gamma)\le c_{0.95}\}$, where $LR^{\rm W}_N$ is computed from the within criterion and the within residual variance, with $\eta^2=1$. Second, the corrected least squares estimator, computed by Steps~3--5 of Section~\ref{sec:practice}, that is, starting from $\hat\gamma_{\rm W}$, with at most ten iterations. Its confidence interval is that of Section~\ref{sec:ci}, with the Epanechnikov kernel and bandwidth $h=2.34\,s_z(NT)^{-1/5}$, where $s_z$ is the standard deviation of the pooled $z_{i,t}$.

Coverage is the frequency with which the likelihood ratio statistic evaluated at $\gamma_0$ does not exceed the critical value. To assess the confidence intervals in the setting for which they are derived, Table~\ref{tab:mcgamma} also reports results for a shrinking threshold effect, $\delta_N=\delta_1N^{-1/4}$ (Assumption~\ref{ass:shrink} with $\alpha=1/4$). Here $\delta_1=0.4$ in D1, D2 and D4, and $\delta_1=(0.4,0.5)'$ in D3. This gives $\rho_{2,0}\approx0.126$ for $N=100$ and $\rho_{2,0}\approx0.071$ for $N=1000$. Given the CLS estimate $\hat\gamma$, $\theta$ is estimated by CW and HPJ at $\hat\gamma$, as in Step~6 of Section~\ref{sec:practice}. Size and power are evaluated at the nominal 5\% significance level, by testing $H_0:\theta_j=\theta_{j,0}+0.05$, respectively.

The sup-Wald statistic is computed over 40 equally spaced quantiles of the pooled $z_{i,t}$ between the 5th and 95th percentiles, with $B=199$ bootstrap draws. Data are generated with $\delta_0=\lambda\delta_1$ and $\lambda\in\{0,0.25,0.5\}$. The case $\lambda=0$ gives the size of the test, and the other cases its power.

We restrict attention to D1–D3, since the primary purpose of D4 is to examine the distortion of the within criterion when the threshold variable is nonstationary.


\begin{landscape}
\begin{table}[p]
	\centering\footnotesize
	\setlength{\tabcolsep}{3pt}
	\caption{Known threshold: bias, RMSE and size.}
	\label{tab:mcknown}
	\IfFileExists{tab_mc_known.tex}{\resizebox{\ifdim\width>\linewidth\linewidth\else\width\fi}{!}{\begin{tabular}{lll*{18}{r}}
\toprule
&&& \multicolumn{9}{c}{$N=100$} & \multicolumn{9}{c}{$N=1000$}\\
\cmidrule(lr){4-12}\cmidrule(lr){13-21}
&&& \multicolumn{3}{c}{Bias} & \multicolumn{3}{c}{RMSE} & \multicolumn{3}{c}{Size} & \multicolumn{3}{c}{Bias} & \multicolumn{3}{c}{RMSE} & \multicolumn{3}{c}{Size}\\
\cmidrule(lr){4-6}\cmidrule(lr){7-9}\cmidrule(lr){10-12}\cmidrule(lr){13-15}\cmidrule(lr){16-18}\cmidrule(lr){19-21}
Design & $T$ &  & W & CW & HPJ & W & CW & HPJ & W & CW & HPJ & W & CW & HPJ & W & CW & HPJ & W & CW & HPJ\\
\midrule
D1 & 5 & $\rho_1$ & -0.262 & -0.002 & -0.017 & 0.266 & 0.067 & 0.075 & 1.000 & 0.049 & 0.078 & -0.259 & 0.000 & -0.012 & 0.259 & 0.021 & 0.026 & 1.000 & 0.051 & 0.097\\
 &  & $\rho_2$ & -0.034 & 0.001 & 0.038 & 0.053 & 0.043 & 0.067 & 0.143 & 0.060 & 0.109 & -0.033 & 0.000 & 0.037 & 0.036 & 0.014 & 0.041 & 0.732 & 0.058 & 0.547\\
 & 10 & $\rho_1$ & -0.129 & -0.000 & 0.002 & 0.132 & 0.035 & 0.042 & 0.988 & 0.064 & 0.063 & -0.128 & 0.000 & 0.002 & 0.128 & 0.011 & 0.013 & 1.000 & 0.054 & 0.049\\
 &  & $\rho_2$ & -0.010 & -0.000 & 0.014 & 0.030 & 0.029 & 0.035 & 0.074 & 0.064 & 0.082 & -0.010 & -0.000 & 0.015 & 0.013 & 0.009 & 0.018 & 0.186 & 0.054 & 0.293\\
 & 20 & $\rho_1$ & -0.064 & -0.001 & 0.002 & 0.067 & 0.022 & 0.024 & 0.875 & 0.054 & 0.047 & -0.063 & -0.000 & 0.002 & 0.063 & 0.007 & 0.008 & 1.000 & 0.046 & 0.052\\
 &  & $\rho_2$ & -0.003 & -0.000 & 0.004 & 0.020 & 0.019 & 0.021 & 0.053 & 0.054 & 0.061 & -0.003 & -0.000 & 0.005 & 0.007 & 0.006 & 0.008 & 0.066 & 0.051 & 0.108\\
\addlinespace
D2 & 5 & $\rho_1$ & -0.273 & 0.002 & -0.017 & 0.277 & 0.074 & 0.083 & 1.000 & 0.056 & 0.083 & -0.272 & -0.000 & -0.017 & 0.273 & 0.023 & 0.030 & 1.000 & 0.051 & 0.103\\
 &  & $\rho_2$ & -0.028 & 0.002 & 0.044 & 0.057 & 0.053 & 0.083 & 0.092 & 0.056 & 0.100 & -0.027 & 0.000 & 0.043 & 0.032 & 0.017 & 0.049 & 0.405 & 0.050 & 0.493\\
 & 10 & $\rho_1$ & -0.138 & -0.001 & -0.002 & 0.141 & 0.037 & 0.043 & 0.991 & 0.054 & 0.052 & -0.136 & -0.000 & -0.000 & 0.137 & 0.012 & 0.014 & 1.000 & 0.050 & 0.053\\
 &  & $\rho_2$ & -0.004 & -0.000 & 0.021 & 0.033 & 0.033 & 0.045 & 0.058 & 0.052 & 0.086 & -0.003 & 0.000 & 0.021 & 0.011 & 0.010 & 0.024 & 0.072 & 0.059 & 0.404\\
 & 20 & $\rho_1$ & -0.068 & -0.000 & 0.002 & 0.071 & 0.024 & 0.026 & 0.863 & 0.054 & 0.058 & -0.067 & -0.000 & 0.002 & 0.067 & 0.008 & 0.009 & 1.000 & 0.057 & 0.057\\
 &  & $\rho_2$ & 0.002 & 0.000 & 0.007 & 0.022 & 0.022 & 0.025 & 0.052 & 0.051 & 0.065 & 0.002 & 0.000 & 0.007 & 0.007 & 0.007 & 0.011 & 0.063 & 0.056 & 0.178\\
\addlinespace
D3 & 5 & $\rho_1$ & -0.085 & 0.001 & 0.044 & 0.090 & 0.032 & 0.063 & 0.805 & 0.059 & 0.158 & -0.085 & -0.000 & 0.041 & 0.085 & 0.010 & 0.044 & 1.000 & 0.047 & 0.830\\
 &  & $\rho_2$ & 0.003 & -0.002 & 0.027 & 0.034 & 0.034 & 0.053 & 0.076 & 0.074 & 0.106 & 0.005 & 0.000 & 0.027 & 0.011 & 0.010 & 0.030 & 0.078 & 0.049 & 0.518\\
 &  & $\beta_1$ & 0.017 & 0.001 & 0.073 & 0.095 & 0.093 & 0.141 & 0.059 & 0.052 & 0.104 & 0.015 & -0.001 & 0.067 & 0.033 & 0.030 & 0.077 & 0.088 & 0.057 & 0.438\\
 &  & $\beta_2$ & -0.033 & -0.000 & 0.020 & 0.158 & 0.156 & 0.197 & 0.065 & 0.062 & 0.056 & -0.031 & 0.001 & 0.023 & 0.056 & 0.047 & 0.064 & 0.095 & 0.049 & 0.066\\
 & 10 & $\rho_1$ & -0.038 & 0.000 & 0.010 & 0.042 & 0.019 & 0.025 & 0.552 & 0.061 & 0.068 & -0.038 & 0.000 & 0.009 & 0.038 & 0.006 & 0.011 & 1.000 & 0.040 & 0.232\\
 &  & $\rho_2$ & 0.005 & -0.001 & 0.006 & 0.021 & 0.021 & 0.025 & 0.063 & 0.054 & 0.071 & 0.006 & -0.000 & 0.007 & 0.009 & 0.007 & 0.010 & 0.152 & 0.050 & 0.152\\
 &  & $\beta_1$ & 0.017 & -0.000 & 0.017 & 0.061 & 0.059 & 0.068 & 0.063 & 0.055 & 0.061 & 0.017 & -0.000 & 0.017 & 0.025 & 0.018 & 0.027 & 0.145 & 0.048 & 0.126\\
 &  & $\beta_2$ & -0.008 & 0.003 & 0.014 & 0.100 & 0.100 & 0.111 & 0.051 & 0.051 & 0.051 & -0.011 & 0.001 & 0.011 & 0.032 & 0.031 & 0.035 & 0.053 & 0.044 & 0.051\\
 & 20 & $\rho_1$ & -0.018 & -0.000 & 0.002 & 0.022 & 0.012 & 0.014 & 0.344 & 0.067 & 0.052 & -0.018 & -0.000 & 0.002 & 0.018 & 0.004 & 0.004 & 0.998 & 0.042 & 0.065\\
 &  & $\rho_2$ & 0.004 & 0.000 & 0.002 & 0.015 & 0.014 & 0.015 & 0.068 & 0.053 & 0.054 & 0.004 & 0.000 & 0.002 & 0.006 & 0.004 & 0.005 & 0.152 & 0.052 & 0.068\\
 &  & $\beta_1$ & 0.012 & 0.001 & 0.005 & 0.042 & 0.040 & 0.043 & 0.065 & 0.050 & 0.058 & 0.010 & -0.001 & 0.004 & 0.016 & 0.012 & 0.014 & 0.122 & 0.052 & 0.059\\
 &  & $\beta_2$ & -0.005 & -0.002 & 0.002 & 0.067 & 0.067 & 0.070 & 0.051 & 0.052 & 0.059 & -0.004 & 0.000 & 0.003 & 0.022 & 0.022 & 0.023 & 0.058 & 0.051 & 0.051\\
\addlinespace
D4 & 5 & $\rho_1$ & -0.272 & 0.002 & -0.025 & 0.277 & 0.076 & 0.087 & 0.999 & 0.054 & 0.076 & -0.271 & 0.000 & -0.023 & 0.271 & 0.024 & 0.035 & 1.000 & 0.056 & 0.153\\
 &  & $\rho_2$ & -0.038 & 0.000 & 0.063 & 0.067 & 0.058 & 0.105 & 0.129 & 0.056 & 0.124 & -0.036 & 0.000 & 0.063 & 0.040 & 0.017 & 0.068 & 0.551 & 0.047 & 0.693\\
 & 10 & $\rho_1$ & -0.140 & -0.001 & -0.003 & 0.144 & 0.040 & 0.047 & 0.982 & 0.049 & 0.062 & -0.138 & -0.000 & -0.002 & 0.139 & 0.013 & 0.015 & 1.000 & 0.059 & 0.059\\
 &  & $\rho_2$ & -0.001 & 0.000 & 0.036 & 0.036 & 0.035 & 0.059 & 0.064 & 0.068 & 0.142 & -0.000 & -0.000 & 0.036 & 0.011 & 0.011 & 0.039 & 0.046 & 0.047 & 0.731\\
 & 20 & $\rho_1$ & -0.069 & -0.000 & 0.002 & 0.073 & 0.025 & 0.028 & 0.843 & 0.055 & 0.053 & -0.068 & -0.000 & 0.001 & 0.069 & 0.008 & 0.009 & 1.000 & 0.043 & 0.043\\
 &  & $\rho_2$ & 0.005 & -0.000 & 0.015 & 0.023 & 0.022 & 0.031 & 0.067 & 0.064 & 0.099 & 0.005 & 0.000 & 0.015 & 0.009 & 0.007 & 0.017 & 0.114 & 0.045 & 0.426\\
\bottomrule
\end{tabular}
}}{}
	\par\smallskip
	\parbox{\linewidth}{\footnotesize W: within; CW: corrected within; HPJ: half-panel jackknife. }
\end{table}
\end{landscape}

\begin{landscape}
\begin{table}[p]
	\centering\footnotesize
	\setlength{\tabcolsep}{3pt}
	\caption{Estimation of the threshold: bias, RMSE and coverage of nominal $95\%$ confidence intervals.}
	\label{tab:mcgamma}
	\IfFileExists{tab_mc_gamma.tex}{\resizebox{\ifdim\width>\linewidth\linewidth\else\width\fi}{!}{\begin{tabular}{lll*{12}{r}}
\toprule
&&& \multicolumn{6}{c}{Fixed threshold effect} & \multicolumn{6}{c}{Shrinking threshold effect, $\delta_N=\delta_1N^{-1/4}$}\\
\cmidrule(lr){4-9}\cmidrule(lr){10-15}
&&& \multicolumn{2}{c}{Bias} & \multicolumn{2}{c}{RMSE} & \multicolumn{2}{c}{Coverage} & \multicolumn{2}{c}{Bias} & \multicolumn{2}{c}{RMSE} & \multicolumn{2}{c}{Coverage}\\
\cmidrule(lr){4-5}\cmidrule(lr){6-7}\cmidrule(lr){8-9}\cmidrule(lr){10-11}\cmidrule(lr){12-13}\cmidrule(lr){14-15}
Design & $N$ & $T$ & W & CLS & W & CLS & W & CLS & W & CLS & W & CLS & W & CLS\\
\midrule
D1 & 100 & 5 & -0.001 & -0.007 & 0.048 & 0.046 & 0.968 & 0.968 & -0.001 & -0.012 & 0.652 & 0.640 & 0.943 & 0.921\\
 &  & 10 & -0.000 & -0.003 & 0.022 & 0.021 & 0.973 & 0.972 & 0.010 & 0.010 & 0.378 & 0.374 & 0.951 & 0.942\\
 &  & 20 & -0.001 & -0.001 & 0.010 & 0.010 & 0.979 & 0.980 & 0.003 & -0.001 & 0.175 & 0.176 & 0.954 & 0.949\\
\addlinespace[2pt]
 & 1000 & 5 & -0.000 & -0.001 & 0.004 & 0.004 & 0.977 & 0.970 & 0.013 & 0.006 & 0.326 & 0.316 & 0.940 & 0.939\\
 &  & 10 & -0.000 & -0.000 & 0.002 & 0.002 & 0.972 & 0.972 & 0.000 & 0.002 & 0.114 & 0.107 & 0.951 & 0.955\\
 &  & 20 & -0.000 & -0.000 & 0.001 & 0.001 & 0.976 & 0.975 & -0.000 & -0.000 & 0.043 & 0.044 & 0.951 & 0.950\\
\addlinespace[2pt]
\addlinespace
D2 & 100 & 5 & -0.006 & -0.014 & 0.069 & 0.065 & 0.965 & 0.956 & -0.003 & 0.004 & 0.817 & 0.801 & 0.925 & 0.896\\
 &  & 10 & -0.002 & -0.004 & 0.026 & 0.026 & 0.972 & 0.969 & 0.001 & -0.005 & 0.514 & 0.500 & 0.946 & 0.938\\
 &  & 20 & -0.001 & -0.001 & 0.012 & 0.012 & 0.968 & 0.964 & -0.002 & -0.005 & 0.233 & 0.232 & 0.949 & 0.944\\
\addlinespace[2pt]
 & 1000 & 5 & -0.000 & -0.001 & 0.006 & 0.005 & 0.968 & 0.972 & 0.021 & 0.003 & 0.444 & 0.433 & 0.938 & 0.940\\
 &  & 10 & -0.000 & -0.000 & 0.002 & 0.002 & 0.974 & 0.976 & 0.003 & 0.003 & 0.172 & 0.167 & 0.943 & 0.946\\
 &  & 20 & -0.000 & -0.000 & 0.001 & 0.001 & 0.975 & 0.977 & 0.001 & -0.001 & 0.054 & 0.056 & 0.954 & 0.952\\
\addlinespace[2pt]
\addlinespace
D3 & 100 & 5 & -0.003 & -0.007 & 0.027 & 0.028 & 0.979 & 0.978 & -0.117 & -0.131 & 0.601 & 0.609 & 0.921 & 0.903\\
 &  & 10 & -0.002 & -0.003 & 0.012 & 0.013 & 0.983 & 0.985 & -0.023 & -0.021 & 0.257 & 0.260 & 0.944 & 0.939\\
 &  & 20 & -0.001 & -0.001 & 0.006 & 0.006 & 0.982 & 0.980 & -0.004 & -0.004 & 0.081 & 0.081 & 0.960 & 0.956\\
\addlinespace[2pt]
 & 1000 & 5 & -0.000 & -0.001 & 0.003 & 0.003 & 0.978 & 0.986 & -0.009 & -0.015 & 0.180 & 0.203 & 0.932 & 0.940\\
 &  & 10 & -0.000 & -0.000 & 0.001 & 0.001 & 0.983 & 0.985 & -0.001 & -0.000 & 0.053 & 0.050 & 0.954 & 0.955\\
 &  & 20 & -0.000 & -0.000 & 0.001 & 0.001 & 0.990 & 0.991 & -0.001 & -0.001 & 0.024 & 0.025 & 0.950 & 0.950\\
\addlinespace[2pt]
\addlinespace
D4 & 100 & 5 & 0.014 & -0.014 & 0.118 & 0.097 & 0.958 & 0.953 & -0.006 & -0.018 & 1.151 & 0.901 & 0.934 & 0.907\\
 &  & 10 & 0.000 & -0.005 & 0.035 & 0.033 & 0.971 & 0.973 & 0.021 & -0.023 & 0.626 & 0.581 & 0.946 & 0.930\\
 &  & 20 & -0.000 & -0.001 & 0.014 & 0.014 & 0.979 & 0.979 & 0.001 & -0.003 & 0.271 & 0.264 & 0.946 & 0.942\\
\addlinespace[2pt]
 & 1000 & 5 & 0.001 & -0.001 & 0.008 & 0.008 & 0.967 & 0.966 & -0.200 & -0.017 & 1.183 & 0.488 & 0.888 & 0.946\\
 &  & 10 & -0.000 & -0.001 & 0.003 & 0.003 & 0.975 & 0.977 & 0.020 & -0.003 & 0.223 & 0.177 & 0.959 & 0.941\\
 &  & 20 & -0.000 & -0.000 & 0.001 & 0.001 & 0.969 & 0.972 & -0.000 & -0.002 & 0.064 & 0.062 & 0.962 & 0.957\\
\addlinespace[2pt]
\bottomrule
\end{tabular}
}}{}
	\par\smallskip
	\parbox{\linewidth}{\footnotesize W: minimiser of the within sum of squared residuals; CLS: corrected least squares estimator  started at W.}
\end{table}
\end{landscape}

\begin{landscape}
\begin{table}[p]
	\centering\footnotesize
	\setlength{\tabcolsep}{3pt}
	\caption{Estimated threshold: bias, RMSE, size and power for $\theta$.}
	\label{tab:mctheta}
	\IfFileExists{tab_mc_theta_est.tex}{\resizebox{\ifdim\width>\linewidth\linewidth\else\width\fi}{!}{\begin{tabular}{lll*{16}{r}}
\toprule
&&& \multicolumn{8}{c}{$N=100$} & \multicolumn{8}{c}{$N=1000$}\\
\cmidrule(lr){4-11}\cmidrule(lr){12-19}
&&& \multicolumn{2}{c}{Bias} & \multicolumn{2}{c}{RMSE} & \multicolumn{2}{c}{Size} & \multicolumn{2}{c}{Power} & \multicolumn{2}{c}{Bias} & \multicolumn{2}{c}{RMSE} & \multicolumn{2}{c}{Size} & \multicolumn{2}{c}{Power}\\
\cmidrule(lr){4-5}\cmidrule(lr){6-7}\cmidrule(lr){8-9}\cmidrule(lr){10-11}\cmidrule(lr){12-13}\cmidrule(lr){14-15}\cmidrule(lr){16-17}\cmidrule(lr){18-19}
Design & $T$ &  & CW & HPJ & CW & HPJ & CW & HPJ & CW & HPJ & CW & HPJ & CW & HPJ & CW & HPJ & CW & HPJ\\
\midrule
D1 & 5 & $\rho_1$ & -0.001 & -0.016 & 0.070 & 0.076 & 0.062 & 0.072 & 0.176 & 0.195 & 0.000 & -0.013 & 0.021 & 0.026 & 0.049 & 0.090 & 0.661 & 0.769\\
 &  & $\rho_2$ & 0.006 & 0.043 & 0.044 & 0.070 & 0.060 & 0.128 & 0.192 & 0.059 & 0.000 & 0.037 & 0.013 & 0.040 & 0.046 & 0.560 & 0.955 & 0.122\\
 & 10 & $\rho_1$ & -0.002 & 0.000 & 0.035 & 0.042 & 0.062 & 0.058 & 0.325 & 0.267 & -0.000 & 0.002 & 0.011 & 0.013 & 0.057 & 0.048 & 0.994 & 0.957\\
 &  & $\rho_2$ & 0.001 & 0.016 & 0.029 & 0.036 & 0.065 & 0.086 & 0.422 & 0.203 & -0.000 & 0.015 & 0.009 & 0.018 & 0.049 & 0.307 & 1.000 & 0.929\\
 & 20 & $\rho_1$ & -0.001 & 0.002 & 0.023 & 0.025 & 0.064 & 0.064 & 0.635 & 0.508 & -0.000 & 0.002 & 0.007 & 0.008 & 0.044 & 0.052 & 1.000 & 1.000\\
 &  & $\rho_2$ & 0.001 & 0.005 & 0.020 & 0.022 & 0.064 & 0.076 & 0.729 & 0.587 & 0.000 & 0.005 & 0.006 & 0.008 & 0.049 & 0.133 & 1.000 & 1.000\\
\addlinespace
D2 & 5 & $\rho_1$ & -0.000 & -0.022 & 0.073 & 0.083 & 0.058 & 0.072 & 0.148 & 0.165 & -0.000 & -0.016 & 0.023 & 0.030 & 0.046 & 0.102 & 0.595 & 0.745\\
 &  & $\rho_2$ & 0.008 & 0.051 & 0.053 & 0.089 & 0.064 & 0.126 & 0.144 & 0.063 & -0.000 & 0.042 & 0.017 & 0.048 & 0.052 & 0.478 & 0.852 & 0.074\\
 & 10 & $\rho_1$ & -0.003 & -0.003 & 0.038 & 0.045 & 0.059 & 0.065 & 0.314 & 0.249 & -0.001 & -0.001 & 0.012 & 0.014 & 0.050 & 0.053 & 0.989 & 0.945\\
 &  & $\rho_2$ & 0.003 & 0.024 & 0.033 & 0.046 & 0.060 & 0.097 & 0.309 & 0.121 & 0.000 & 0.021 & 0.011 & 0.025 & 0.061 & 0.409 & 0.998 & 0.631\\
 & 20 & $\rho_1$ & -0.001 & 0.001 & 0.024 & 0.027 & 0.058 & 0.062 & 0.584 & 0.469 & 0.000 & 0.002 & 0.008 & 0.009 & 0.059 & 0.067 & 1.000 & 1.000\\
 &  & $\rho_2$ & 0.001 & 0.008 & 0.022 & 0.025 & 0.053 & 0.069 & 0.618 & 0.420 & 0.000 & 0.007 & 0.007 & 0.011 & 0.052 & 0.164 & 1.000 & 1.000\\
\addlinespace
D3 & 5 & $\rho_1$ & -0.003 & 0.041 & 0.032 & 0.061 & 0.061 & 0.150 & 0.408 & 0.071 & -0.000 & 0.042 & 0.010 & 0.044 & 0.049 & 0.837 & 1.000 & 0.092\\
 &  & $\rho_2$ & 0.002 & 0.030 & 0.033 & 0.054 & 0.069 & 0.116 & 0.331 & 0.093 & -0.000 & 0.027 & 0.010 & 0.030 & 0.052 & 0.505 & 0.999 & 0.404\\
 &  & $\beta_1$ & -0.002 & 0.067 & 0.096 & 0.140 & 0.071 & 0.098 & 0.106 & 0.068 & 0.001 & 0.070 & 0.029 & 0.079 & 0.043 & 0.476 & 0.393 & 0.075\\
 &  & $\beta_2$ & 0.002 & 0.026 & 0.156 & 0.199 & 0.061 & 0.058 & 0.071 & 0.061 & -0.000 & 0.023 & 0.048 & 0.064 & 0.046 & 0.068 & 0.173 & 0.069\\
 & 10 & $\rho_1$ & -0.001 & 0.009 & 0.019 & 0.025 & 0.069 & 0.070 & 0.775 & 0.463 & -0.000 & 0.009 & 0.006 & 0.011 & 0.048 & 0.228 & 1.000 & 1.000\\
 &  & $\rho_2$ & 0.001 & 0.009 & 0.021 & 0.026 & 0.065 & 0.072 & 0.640 & 0.407 & 0.000 & 0.007 & 0.007 & 0.011 & 0.059 & 0.172 & 1.000 & 0.999\\
 &  & $\beta_1$ & 0.000 & 0.018 & 0.060 & 0.070 & 0.061 & 0.075 & 0.147 & 0.092 & 0.000 & 0.018 & 0.019 & 0.028 & 0.054 & 0.139 & 0.757 & 0.337\\
 &  & $\beta_2$ & -0.001 & 0.008 & 0.098 & 0.107 & 0.053 & 0.045 & 0.084 & 0.061 & -0.000 & 0.009 & 0.032 & 0.037 & 0.054 & 0.056 & 0.349 & 0.217\\
 & 20 & $\rho_1$ & -0.000 & 0.002 & 0.012 & 0.013 & 0.060 & 0.055 & 0.984 & 0.942 & 0.000 & 0.002 & 0.004 & 0.005 & 0.054 & 0.080 & 1.000 & 1.000\\
 &  & $\rho_2$ & 0.000 & 0.002 & 0.014 & 0.016 & 0.065 & 0.064 & 0.936 & 0.876 & -0.000 & 0.002 & 0.004 & 0.005 & 0.049 & 0.065 & 1.000 & 1.000\\
 &  & $\beta_1$ & 0.000 & 0.004 & 0.039 & 0.042 & 0.049 & 0.051 & 0.243 & 0.204 & -0.000 & 0.004 & 0.012 & 0.014 & 0.046 & 0.065 & 0.981 & 0.929\\
 &  & $\beta_2$ & -0.001 & 0.002 & 0.068 & 0.071 & 0.054 & 0.057 & 0.119 & 0.107 & 0.000 & 0.003 & 0.022 & 0.023 & 0.055 & 0.053 & 0.635 & 0.536\\
\addlinespace
D4 & 5 & $\rho_1$ & -0.006 & -0.031 & 0.076 & 0.093 & 0.059 & 0.103 & 0.173 & 0.203 & -0.001 & -0.023 & 0.024 & 0.035 & 0.060 & 0.151 & 0.584 & 0.781\\
 &  & $\rho_2$ & 0.010 & 0.071 & 0.057 & 0.111 & 0.057 & 0.154 & 0.133 & 0.072 & 0.001 & 0.064 & 0.018 & 0.069 & 0.052 & 0.698 & 0.778 & 0.075\\
 & 10 & $\rho_1$ & -0.004 & -0.004 & 0.040 & 0.048 & 0.057 & 0.068 & 0.295 & 0.251 & -0.001 & -0.003 & 0.013 & 0.015 & 0.053 & 0.053 & 0.979 & 0.944\\
 &  & $\rho_2$ & 0.003 & 0.038 & 0.035 & 0.061 & 0.060 & 0.152 & 0.301 & 0.073 & 0.000 & 0.037 & 0.011 & 0.040 & 0.054 & 0.749 & 0.995 & 0.146\\
 & 20 & $\rho_1$ & -0.002 & 0.000 & 0.025 & 0.028 & 0.059 & 0.065 & 0.540 & 0.452 & 0.000 & 0.002 & 0.008 & 0.009 & 0.043 & 0.046 & 1.000 & 1.000\\
 &  & $\rho_2$ & 0.001 & 0.016 & 0.023 & 0.031 & 0.067 & 0.101 & 0.602 & 0.268 & -0.000 & 0.015 & 0.007 & 0.017 & 0.048 & 0.426 & 1.000 & 0.989\\
\bottomrule
\end{tabular}
}}{\tbc{Run the simulation code to generate this table.}}
	\par\smallskip
	\parbox{\linewidth}{\footnotesize CW and HPJ are computed at the CLS estimate $\hat\gamma$.}
\end{table}
\end{landscape}

\begin{table}[htbp]
	\centering\footnotesize
	\caption{Rejection frequencies of the bootstrap sup-Wald test at the $5\%$ level.}
	\label{tab:mcboot}
	\IfFileExists{tab_mc_boot.tex}{\begin{tabular}{ll*{6}{r}}
\toprule
&& \multicolumn{3}{c}{$N=100$} & \multicolumn{3}{c}{$N=1000$}\\
\cmidrule(lr){3-5}\cmidrule(lr){6-8}
Design & $T$ & $\lambda=0$ & $\lambda=0.25$ & $\lambda=0.5$ & $\lambda=0$ & $\lambda=0.25$ & $\lambda=0.5$\\
\midrule
D1 & 5 & 0.084 & 0.369 & 0.945 & 0.054 & 0.999 & 1.000\\
 & 10 & 0.075 & 0.689 & 1.000 & 0.050 & 1.000 & 1.000\\
 & 20 & 0.075 & 0.946 & 1.000 & 0.053 & 1.000 & 1.000\\
\addlinespace
D2 & 5 & 0.102 & 0.286 & 0.786 & 0.067 & 0.982 & 1.000\\
 & 10 & 0.088 & 0.547 & 0.989 & 0.050 & 1.000 & 1.000\\
 & 20 & 0.084 & 0.860 & 1.000 & 0.058 & 1.000 & 1.000\\
\addlinespace
D3 & 5 & 0.112 & 0.571 & 0.994 & 0.064 & 1.000 & 1.000\\
 & 10 & 0.087 & 0.925 & 1.000 & 0.045 & 1.000 & 1.000\\
 & 20 & 0.082 & 0.999 & 1.000 & 0.046 & 1.000 & 1.000\\
\bottomrule
\end{tabular}
}{\tbc{Run the simulation code to generate this table.}}
	\par\smallskip
	\parbox{0.9\linewidth}{\footnotesize Data are generated with $\delta_0=\lambda\delta_1$; the columns $\lambda=0$ give the size of the test.}
\end{table}

Table~\ref{tab:mcknown} reports the results with a known threshold. The within estimator is severely biased when $T$ is small. In D1 with $N=1000$ and $T=5$, its biases for $\rho_1$ and $\rho_2$ are $-0.259$ and $-0.033$, close to the exact values of $-0.258$ and $-0.034$ implied by Theorem~\ref{thm:thr}. In D3 the bias spills over to $\beta_1$, as Proposition~\ref{prop:general} predicts. The CW estimator is essentially unbiased in every design, including D4. Its tests are correctly sized for $N=1000$, and over-reject only mildly for $N=100$, with rejection rates of at most $0.074$, as is typical of sandwich variance estimators in small samples.
Although the HPJ removes most of the bias in the autoregressive coefficient of the lower regime, it tends to overcorrect the difference in persistence across regimes. This suggests that the higher-order terms in the bias expansion may be particularly important for the threshold coefficient. As a consequence, increasing the cross-sectional dimension while keeping \(T\) fixed can substantially exacerbate size distortions, since the remaining bias does not vanish whereas the standard errors become smaller.

When the threshold effect is fixed, both the W and CLS estimators locate the threshold very accurately. Their RMSEs fall roughly in proportion to $N^{-1}$, as expected of superconsistent estimators: in D1 with $T=5$, from $0.048$ for $N=100$ to $0.004$ for $N=1000$. They also fall quickly with $T$. Both intervals have coverage between $0.953$ and $0.991$. They are therefore conservative, as is typical of intervals derived under small-threshold asymptotics when the threshold effect is large \citep{hansen2000}.

We next consider shrinking threshold effects. This is the setting for which the intervals are derived, and the coverage of the CLS interval is close to the nominal level. It lies between $0.939$ and $0.957$ for $N=1000$, and, for $N=100$, between $0.930$ and $0.956$ when $T\ge10$. For $N=100$ and $T=5$, the CLS interval under-covers slightly, with coverage between $0.896$ and $0.921$, probably because $\hat\eta^2$ is then estimated from few observations near the threshold. In D1--D3, where the threshold variable is stationary, the W and CLS estimates are nearly identical with both fixed and shrinking threshold effects. In these designs the Nickell bias therefore distorts the within criterion very little. The W interval also has coverage close to the nominal level, between $0.921$ and $0.960$, although nothing in Section~\ref{sec:ci} justifies it.

In D4, where the threshold variable trends, the correction matters. With a shrinking threshold effect, $N=1000$ and $T=5$, the CLS estimator has a bias of $-0.017$, an RMSE of $0.488$ and coverage of $94.6\%$, compared with $-0.200$, $1.183$ and $88.8\%$ for the uncorrected estimator. The difference diminishes as $T$ grows. Since the CLS iterations start from the W estimate, these results also show that they largely remove the bias of a poor starting value. The threshold nevertheless remains imprecisely estimated in this design, because the threshold effect is small.

Table~\ref{tab:mctheta} reports the results for CW and HPJ at the CLS estimate of the threshold. For the CW estimator they are very close to those with a known threshold. Estimating the threshold therefore has no noticeable effect on inference on $\theta$, as Proposition~\ref{prop:cls} predicts. The HPJ tests on $\rho_2$ continue to over-reject: for $N=1000$ and $T=5$, the rejection rate is between $0.478$ and $0.698$ across designs.

Table~\ref{tab:mcboot} reports the rejection frequencies of the bootstrap sup-Wald test. For $N=1000$ the test is correctly sized, with rejection rates between $0.045$ and $0.067$. For $N=100$ it over-rejects mildly, with rejection rates between $0.075$ and $0.112$ that decrease with $T$. This is consistent with the mild over-rejection of the CW tests for $N=100$, which the supremum over $\gamma$ amplifies. Power increases quickly with the size of the threshold effect, with $T$ and with $N$.

\section{Conclusions}\label{sec:conc}
This paper extends the analysis of the Nickell bias to dynamic panel data models in which persistence and, potentially, the effects of additional regressors vary across regimes. We show that the incidental parameter problem has implications that are absent from linear dynamic panel models. In particular, the inconsistency of the within estimator in a threshold autoregression depends on the probability of occupying each regime and on the second moment of the individual effects. Moreover, the within estimator attenuates the estimated difference in persistence across regimes, potentially understating the extent of asymmetric economic adjustment.

By exploiting the exact expression for the bias of the within score, we develop a corrected within estimator that is consistent and asymptotically normal for a fixed number of time periods. When the threshold is unknown, correcting the slope estimates alone is insufficient, since the Nickell bias may also distort the criterion used to locate the threshold. We address this problem by developing a corrected least squares criterion, complemented by procedures for inference on the threshold and testing for the presence of threshold effects.

The Monte Carlo results illustrate the advantages of the proposed methods in short panels. In particular, although the half-panel jackknife can substantially reduce the bias in estimated persistence, higher-order biases may remain important for the estimated differences across regimes, resulting in substantial size distortions when the cross-sectional dimension is large relative to the time dimension.

Our results provide a transparent and computationally tractable framework for estimating dynamic panel threshold models under strict exogeneity. Extensions accommodating more general forms of error dependence, predetermined regressors and endogenous threshold variables constitute promising directions for future research.

\clearpage
\appendix
\renewcommand{\thesection}{\Alph{section}}

\refstepcounter{section}\label{app:proofs}
\section*{Appendix \thesection. Proofs}

\section{Proofs}\label{app:proofs}

Throughout this appendix the subscript $i$ is dropped whenever this causes no confusion. Empty sums are zero and empty products are one. Vectors are $T\times1$ unless stated otherwise. In Sections~\ref{app:prelim}--\ref{app:an} the threshold $\gamma$ is known, and we write $d_t=d_{i,t}(\gamma)$. Recall $\kappa_T(\phi)$ from Lemma~\ref{lem:score}, and $g_T(\phi)$ and $B^N(\phi,T)$ from Theorem~\ref{thm:thr}. We write $c_T=(T-1)/T$, so that $g_T(\phi)=c_T-2\phi\kappa_T(\phi)/T^2$. In Sections~\ref{app:mom} and~\ref{app:thr}, $\phi_t=\phi_t(\rho_0)=\rho_{1,0}+\rho_{2,0}d_t$.

\subsection{Preliminaries}\label{app:prelim}

\paragraph{The within transformation} Recall that $Q=I_T-T^{-1}e_Te_T'$. Four facts are used repeatedly.
\begin{itemize}
	\item $Q'=Q$, since $I_T$ and $e_Te_T'$ are symmetric.
	\item $Qe_T=0$, since $e_T'e_T=T$, so that $Qe_T=e_T-T^{-1}e_T(e_T'e_T)=0$.
	\item $QQ=Q$, since $QQ=Q(I_T-T^{-1}e_Te_T')=Q-T^{-1}(Qe_T)e_T'=Q$.
	\item $\tr Q=T-1$, since $\tr(e_Te_T')=e_T'e_T=T$.
\end{itemize}
Let $a$ and $b$ be $T\times1$ vectors, $\bar a=T^{-1}\sum_ta_t$, $\bar b=T^{-1}\sum_tb_t$, $\tilde a_t=a_t-\bar a$ and $\tilde b_t=b_t-\bar b$, so that $Qa=(\tilde a_1,\dots,\tilde a_T)'$ and $Qb=(\tilde b_1,\dots,\tilde b_T)'$. Then
\begin{align}
	\sum_{t=1}^T\tilde a_t&=e_T'Qa=(Qe_T)'a=0,\label{A:sum0}\\
	a'Qb&=\sum_{t=1}^T\tilde a_t\tilde b_t=\sum_{t=1}^T\tilde a_tb_t=\sum_{t=1}^Ta_t\tilde b_t,\label{A:onetilde}\\
	a'Qb&=a'b-\frac1T(e_T'a)(e_T'b)=\sum_{t=1}^Ta_tb_t-\frac1T\sum_{t=1}^T\sum_{s=1}^Ta_tb_s.\label{A:double}
\end{align}
For (\ref{A:onetilde}), write $a'Qb=(Qa)'(Qb)=(Qa)'b=a'(Qb)$. For (\ref{A:double}), multiply out $a'(I_T-T^{-1}e_Te_T')b$. Taking $b=a$ in (\ref{A:double}) and dividing by $T$,
\begin{equation}\label{A:var}
	\frac1Ta'Qa=\frac1T\sum_{t=1}^T\tilde a_t^2=\frac1T\sum_{t=1}^Ta_t^2-\bar a^2 .
\end{equation}
If $A$ and $B$ are matrices with $T$ rows, the $(j,k)$ element of $A'QB$ is $a_j'Qb_k$, where $a_j$ and $b_k$ are the $j$th column of $A$ and the $k$th column of $B$. All of the above therefore applies element by element.

\paragraph{Second moment of a mean}
Suppose $a_1,\dots,a_T$ are random with $\E a_ta_s=\vartheta_{|t-s|}$. Exactly $T$ pairs $(t,s)$ have $|t-s|=0$, and exactly $2(T-k)$ pairs have $|t-s|=k\ge1$. Hence
\begin{equation}\label{A:meanvar}
	\E\bar a^2=\frac1{T^2}\sum_{t=1}^T\sum_{s=1}^T\vartheta_{|t-s|}
	=\frac1{T^2}\Big(T\vartheta_0+2\sum_{k=1}^{T-1}(T-k)\vartheta_k\Big).
\end{equation}

\paragraph{Quadratic forms in the errors}

\begin{lemma}\label{lem:qf}
	Let $\varepsilon=(\varepsilon_1,\dots,\varepsilon_T)'$ and let $\mathcal G$ be a $\sigma$-field such that $\E(\varepsilon_t\mid\mathcal G)=0$ and $\E(\varepsilon_t\varepsilon_s\mid\mathcal G)=\varsigma^2\mathbb{I}\{t=s\}$ for all $t,s$, where $\varsigma^2$ is $\mathcal G$-measurable. Let $b$ be a $\mathcal G$-measurable vector and $M$ a $\mathcal G$-measurable $T\times T$ matrix, such that $\E|b_t\varepsilon_t|<\infty$ and $\E|M_{ts}\varepsilon_t\varepsilon_s|<\infty$ for all $t,s$. Then
	\[
	\text{(a)}\quad \E(b'\varepsilon\mid\mathcal G)=0,\qquad\qquad \text{(b)}\quad \E(\varepsilon'M\varepsilon\mid\mathcal G)=\varsigma^2\tr M .
	\]
\end{lemma}

\begin{proof}
	(a) $b'\varepsilon=\sum_tb_t\varepsilon_t$, and $\E(b_t\varepsilon_t\mid\mathcal G)=b_t\E(\varepsilon_t\mid\mathcal G)=0$ because $b_t$ is $\mathcal G$-measurable.
	
	(b) $\varepsilon'M\varepsilon=\sum_t\sum_sM_{ts}\varepsilon_t\varepsilon_s$, and $\E(M_{ts}\varepsilon_t\varepsilon_s\mid\mathcal G)=M_{ts}\E(\varepsilon_t\varepsilon_s\mid\mathcal G)=\varsigma^2M_{ts}\mathbb{I}\{t=s\}$. Summing over $t$ and $s$ leaves $\varsigma^2\sum_tM_{tt}=\varsigma^2\tr M$.
\end{proof}

\begin{lemma}\label{lem:h}
	Let $T\ge2$ and $\phi\in\mathbb R$. Then:
	\begin{enumerate}
		\item[(a)] $\displaystyle\sum_{t=1}^T\sum_{s=1}^{t-1}\phi^{t-1-s}=\kappa_T(\phi)$;
		\item[(b)] $\displaystyle\sum_{t=1}^{T}\sum_{s=t+1}^{T}\phi^{s-1-t}=\kappa_T(\phi)$;
		\item[(c)] $\displaystyle\sum_{k=1}^{T-1}(T-k)\phi^{k}=\phi\,\kappa_T(\phi)$;
		\item[(d)] if $\phi\ne1$, then $\kappa_T(\phi)=(T-1-T\phi+\phi^T)/(1-\phi)^2$;
		\item[(e)] if $|\phi|<1$, then $\kappa_T(\phi)>0$ and $(1+\phi)\kappa_T(\phi)<T(T-1)$;
		\item[(f)] if $|\phi|<1$, then $g_T(\phi)>0$;
		\item[(g)] if $|\phi|<1$ and $x=\kappa_T(\phi)/\{T(T-1)\}$, then $g_T(\phi)=c_T(1-2\phi x)$ with $1-2\phi x>0$, $B^N(\phi,T)=-(1-\phi^2)x/(1-2\phi x)<0$, and
		\[
		1+xB^N(\phi,T)=\frac{\{1-(1+\phi)x\}\{1+(1-\phi)x\}}{1-2\phi x}\in(0,1).
		\]
	\end{enumerate}
\end{lemma}

\begin{proof}
	(a) For fixed $t$, put $j=t-1-s$. As $s$ runs from $1$ to $t-1$, $j$ runs from $t-2$ down to $0$. The pairs $(t,j)$ satisfy $0\le j\le t-2\le T-2$, and for fixed $j$ the index $t$ runs over $j+2,\dots,T$, which has $T-1-j$ elements. Interchanging the sums,
	\[
	\sum_{t=1}^T\sum_{s=1}^{t-1}\phi^{t-1-s}=\sum_{t=2}^T\sum_{j=0}^{t-2}\phi^j=\sum_{j=0}^{T-2}\sum_{t=j+2}^{T}\phi^j=\sum_{j=0}^{T-2}(T-1-j)\phi^j=\kappa_T(\phi).
	\]
	(b) For fixed $t$, put $j=s-1-t$. As $s$ runs from $t+1$ to $T$, $j$ runs from $0$ to $T-1-t$, and for fixed $j$ the index $t$ runs over $1,\dots,T-1-j$. Therefore
	\[
	\sum_{t=1}^{T}\sum_{s=t+1}^{T}\phi^{s-1-t}=\sum_{t=1}^{T-1}\sum_{j=0}^{T-1-t}\phi^j=\sum_{j=0}^{T-2}\sum_{t=1}^{T-1-j}\phi^j=\sum_{j=0}^{T-2}(T-1-j)\phi^j=\kappa_T(\phi).
	\]
	(c) Put $k=j+1$: $\sum_{k=1}^{T-1}(T-k)\phi^{k}=\sum_{j=0}^{T-2}(T-1-j)\phi^{j+1}=\phi\,\kappa_T(\phi)$.
	
	(d) By the geometric sum, $\sum_{j=0}^{t-2}\phi^j=(1-\phi^{t-1})/(1-\phi)$ and $\sum_{t=2}^T\phi^{t-1}=(\phi-\phi^T)/(1-\phi)$. Hence, by (a),
	\[
	\kappa_T(\phi)=\sum_{t=2}^T\frac{1-\phi^{t-1}}{1-\phi}
	=\frac1{1-\phi}\Big[(T-1)-\frac{\phi-\phi^T}{1-\phi}\Big]
	=\frac{T-1-T\phi+\phi^T}{(1-\phi)^2}.
	\]
	(e) In the first expression in (d), each term $(1-\phi^{t-1})/(1-\phi)$ is positive, because $1-\phi>0$ and $\phi^{t-1}\le|\phi|^{t-1}<1$. Hence $\kappa_T(\phi)>0$. For the bound, shift the index in the second sum:
	\[
	(1+\phi)\kappa_T(\phi)
	=\sum_{j=0}^{T-2}(T-1-j)\phi^j+\sum_{j=1}^{T-1}(T-j)\phi^j
	=\sum_{j=0}^{T-1}a_j\phi^j,
	\]
	where $a_j=(T-1-j)\mathbb{I}\{j\le T-2\}+(T-j)\mathbb{I}\{j\ge1\}\ge1$. Each of the two sums of coefficients equals $1+2+\dots+(T-1)=T(T-1)/2$, so $\sum_{j=0}^{T-1}a_j=T(T-1)$. Since all $a_j>0$, $|\phi|<1$ and $T-1\ge1$,
	\[
	(1+\phi)\kappa_T(\phi)\le\sum_{j=0}^{T-1}a_j|\phi|^j<\sum_{j=0}^{T-1}a_j=T(T-1).
	\]
	(f) If $-1<\phi<0$, then $g_T(\phi)=c_T+2|\phi|\kappa_T(\phi)/T^2\ge c_T>0$ by (e). If $0\le\phi<1$, then (e) gives $\kappa_T(\phi)<T(T-1)/(1+\phi)$, and, using $T(T-1)/T^2=c_T$,
	\[
	g_T(\phi)=c_T-\frac{2\phi \kappa_T(\phi)}{T^2}>c_T-\frac{2\phi\,c_T}{1+\phi}=c_T\,\frac{1-\phi}{1+\phi}>0.
	\]
	(g) Since $T^2c_T=T(T-1)$, $\kappa_T(\phi)=T^2c_Tx$. Hence $g_T(\phi)=c_T(1-2\phi x)$, which is positive by (f), so that $1-2\phi x>0$. Next,
	\[
	B^N(\phi,T)=-\frac{(1-\phi^2)T^2c_Tx}{T^2c_T(1-2\phi x)}=-\frac{(1-\phi^2)x}{1-2\phi x},
	\]
	which is negative because $x>0$ by (e). Finally,
	\[
	1+xB^N(\phi,T)=\frac{1-2\phi x-(1-\phi^2)x^2}{1-2\phi x},
	\]
	and $\{1-(1+\phi)x\}\{1+(1-\phi)x\}=1-2\phi x-(1-\phi^2)x^2$. By (e), $x>0$ and $(1+\phi)x<1$, so both factors are positive. Since $xB^N(\phi,T)<0$, also $1+xB^N(\phi,T)<1$.\qedhere
\end{proof}

\paragraph{Moments of the regime indicator}
Under Assumption~\ref{ass:2}(i), $d_t\in\{0,1\}$, so $d_t^2=d_t$, and $\E d_t=p$. Hence
\begin{align}
	\E(d_t-p)&=0,\label{A:d1}\\
	\E(d_t-p)^2&=\E d_t^2-2p\E d_t+p^2=p(1-p).\label{A:d2}
\end{align}
Adding and subtracting $p\rho_{2,0}$,
\begin{equation}\label{A:phidec}
	\phi_t=\rho_{1,0}+\rho_{2,0} d_t=\bar\phi+\rho_{2,0}(d_t-p).
\end{equation}
Using \eqref{A:d1}--\eqref{A:phidec}, $\E\phi_t=\bar\phi$ and $\E\phi_t^2=\bar\phi^2+\rho_{2,0}^2p(1-p)$. Since $\phi_t$ equals $\rho_{1,0}$ with probability $1-p$ and $\rho_{1,0}+\rho_{2,0}$ with probability $p$, also $\E\phi_t^2=m_2$. Hence
\begin{equation}\label{A:m2}
	m_2=\bar\phi^2+\rho_{2,0}^2p(1-p),\qquad\text{so}\qquad\bar\phi^2\le m_2<1\quad\text{and}\quad|\bar\phi|<1 .
\end{equation}

\subsection{Proof of Lemma~\ref{lem:score}}\label{app:score}

Write $\mathcal G=\mathcal G_i$ and $\phi_t=\phi_t(\rho_0)$, and let $a^*_t=a_i+\beta_{1,0}'x_t+\beta_{2,0}'h_td_t$ be the effective intercept in (\ref{eq:eff}), so that $y_t=a^*_t+\phi_ty_{t-1}+\varepsilon_t$. Both $a^*_t$ and $\phi_t$ are $\mathcal G$-measurable. Conditional on $\mathcal G$, the model is therefore a first-order linear difference equation driven by the shocks $\varepsilon_t$, with a known time-varying intercept and slope. By Assumption~\ref{ass:1}(ii), $\E(\varepsilon_s\mid\mathcal G)=0$ and $\E(\varepsilon_q\varepsilon_s\mid\mathcal G)=\sigma^2\mathbb{I}\{q=s\}$, so Lemma~\ref{lem:qf} applies with $\varsigma^2=\sigma^2$.

\textit{Step 1: solving the recursion.} We show that, for $t=1,\dots,T$,
\begin{equation}\label{A:sol}
	y_{t-1}=\Big(\prod_{k=1}^{t-1}\phi_k\Big)y_0+\sum_{s=1}^{t-1}\Big(\prod_{k=s+1}^{t-1}\phi_k\Big)(a^*_s+\varepsilon_s).
\end{equation}
For $t=1$ both sides equal $y_0$. Suppose \eqref{A:sol} holds for some $t$. Then
\begin{align*}
	y_t&=a^*_t+\varepsilon_t+\phi_ty_{t-1}
	=\Big(\prod_{k=1}^{t}\phi_k\Big)y_0+\sum_{s=1}^{t-1}\Big(\prod_{k=s+1}^{t}\phi_k\Big)(a^*_s+\varepsilon_s)+(a^*_t+\varepsilon_t)\\
	&=\Big(\prod_{k=1}^{t}\phi_k\Big)y_0+\sum_{s=1}^{t}\Big(\prod_{k=s+1}^{t}\phi_k\Big)(a^*_s+\varepsilon_s),
\end{align*}
which is \eqref{A:sol} with $t$ replaced by $t+1$. Let $\Pi$ be the $T\times T$ matrix with elements $\pi_{ts}=\prod_{k=s+1}^{t-1}\phi_k$ if $s\le t-1$ and $\pi_{ts}=0$ if $s\ge t$. Then $\pi_{ts}=\partial y_{t-1}/\partial\varepsilon_s$, and \eqref{A:sol} reads
\begin{equation}\label{A:sol2}
	y_{t-1}=\varpi_t+\sum_{s=1}^T\pi_{ts}\varepsilon_s,\qquad y_{-1}=\varpi+\Pi\varepsilon,\qquad \varpi_t=\Big(\prod_{k=1}^{t-1}\phi_k\Big)y_0+\sum_{s=1}^{t-1}\pi_{ts}a^*_s .
\end{equation}
The matrix $\Pi$ is strictly lower triangular, and both $\varpi$ and $\Pi$ are functions of $(a_i,y_0,z,X)$ only, so they are $\mathcal G$-measurable. The matrix $\Pi$, which describes how $y_{t-1}$ responds to the shocks, depends only on $\rho_0$ and the regime path. The fixed effect, the initial condition and all the regressors, whether or not their coefficients switch, enter only through the level term $\varpi_t$. Finally, $|\pi_{ts}|\le \bar B^T$ with $\bar B=\max\{1,|\rho_{1,0}|,|\rho_{1,0}+\rho_{2,0}|\}$, and $\varpi_t$ has a finite second moment by Assumption~\ref{ass:1}(iii), so that all products below are integrable.

\textit{Step 2: $A_t$ as a sum of products.} We claim that, for any $\rho$,
\[
A_t(\rho)=\sum_{s=1}^{t-1}\prod_{k=s+1}^{t-1}\phi_k(\rho),
\]
so that $A_t(\rho_0)=\sum_s\pi_{ts}$, or $A(\rho_0)=\Pi e_T$. For $t=1$ the sum is empty, which agrees with $A_1=0$. If the claim holds for $t$, then
\[
\sum_{s=1}^{t}\prod_{k=s+1}^{t}\phi_k(\rho)
=1+\phi_t(\rho)\sum_{s=1}^{t-1}\prod_{k=s+1}^{t-1}\phi_k(\rho)
=1+\phi_t(\rho)A_t(\rho)=A_{t+1}(\rho).
\]
Since $a_i$ enters each $a^*_s$ with coefficient one, (\ref{A:sol2}) also gives $\partial y_{t-1}/\partial a_i=\sum_s\pi_{ts}=A_t(\rho_0)$, holding $y_0$ fixed.

\textit{Step 3: the per-period covariances.} By \eqref{A:sol2}, and since $\varpi_t$ and $\pi_{tq}$ are $\mathcal G$-measurable,
\[
\E(y_{t-1}\varepsilon_s\mid\mathcal G)
=\varpi_t\,\E(\varepsilon_s\mid\mathcal G)+\sum_{q=1}^T\pi_{tq}\E(\varepsilon_q\varepsilon_s\mid\mathcal G)
=\sigma^2\pi_{ts}.
\]
Since $\tilde\varepsilon_t=\varepsilon_t-T^{-1}\sum_s\varepsilon_s$ and $\pi_{tt}=0$, Step 2 gives
\begin{equation}\label{A:per}
	\E(y_{t-1}\tilde\varepsilon_t\mid\mathcal G)=\sigma^2\pi_{tt}-\frac{\sigma^2}T\sum_{s=1}^T\pi_{ts}=-\frac{\sigma^2}TA_t(\rho_0).
\end{equation}
This is the first part of (\ref{eq:period}). The level term $\varpi_t$ has dropped out, because it is $\mathcal G$-measurable and multiplies a shock with conditional mean zero. Hence none of the regressors affects \eqref{A:per}, whether or not its coefficient switches. For the second part of (\ref{eq:period}), $v_t$ is $\mathcal G$-measurable, so $\E(v_t\tilde\varepsilon_t\mid\mathcal G)=v_t\,\E(\tilde\varepsilon_t\mid\mathcal G)=0$.

\textit{Step 4: the score.} By \eqref{A:onetilde}, $W'Q\varepsilon=\sum_tw_t\tilde\varepsilon_t$, where $w_t=(y_{t-1},\,y_{t-1}d_t,\,v_t')'$. Since $d_t$ is $\mathcal G$-measurable, Step 3 gives
\[
\E(W'Q\varepsilon\mid\mathcal G)=\sum_{t=1}^T\begin{pmatrix}\E(y_{t-1}\tilde\varepsilon_t\mid\mathcal G)\\d_t\,\E(y_{t-1}\tilde\varepsilon_t\mid\mathcal G)\\\E(v_t\tilde\varepsilon_t\mid\mathcal G)\end{pmatrix}
=-\frac{\sigma^2}T\sum_{t=1}^TA_t(\rho_0)\begin{pmatrix}1\\d_t\\0_{k+l}\end{pmatrix}=-\sigma^2C^w(\rho_0).
\]

\textit{Step 5: the sum of squares.} Lemma~\ref{lem:qf}(b) with $M=Q$ gives $\E(\varepsilon'Q\varepsilon\mid\mathcal G)=\sigma^2\tr Q=(T-1)\sigma^2$.

\textit{Step 6: the expectation of $C_i(\rho)$.} Fix any $\rho$ and write $\phi_k(\rho)=\rho_1+\rho_2 d_k$. By Step 2, $A_t(\rho)$ depends only on $d_2,\dots,d_{t-1}$. Under Assumption~\ref{ass:2}(i) the $d_k$ are independent with $\E\phi_k(\rho)=\rho_1+p\rho_2$, so
\[
\E A_t(\rho)=\sum_{s=1}^{t-1}\prod_{k=s+1}^{t-1}\E\phi_k(\rho)=\sum_{s=1}^{t-1}(\rho_1+p\rho_2)^{t-1-s}.
\]
Moreover, $d_t$ is independent of $A_t(\rho)$, so $\E[A_t(\rho)d_t]=p\,\E A_t(\rho)$. By Lemma~\ref{lem:h}(a),
\[
\E C_i(\rho)=\frac1T\sum_{t=1}^T\E A_t(\rho)\begin{pmatrix}1\\p\end{pmatrix}=\frac1T\kappa_T(\rho_1+p\rho_2)\begin{pmatrix}1\\p\end{pmatrix}.
\]
At $\rho=\rho_0$, $\rho_{1,0}+p\rho_{2,0}=\bar\phi$. \hfill$\square$

\subsection{Proof of Proposition~\ref{prop:general}}\label{app:general}

\textit{Step 1: moments.} By \eqref{A:sol2}, $y_{t-1}=\varpi_t+\sum_s\pi_{ts}\varepsilon_s$, where $|\pi_{ts}|\le\bar B^T$ and $\varpi_t$ has a finite second moment. Hence $y_{t-1}$ has a finite second moment for $t=1,\dots,T$. By \eqref{A:double}, each element of $W'QW$ and of $W'Q\varepsilon$ is a linear combination, with coefficients that do not depend on $i$, of products of two of the variables $y_{t-1}$, the elements of $x_t$ and $\varepsilon_t$, each multiplied by regime indicators. By the Cauchy--Schwarz inequality, these products have finite means.

\textit{Step 2: the probability limit.} By (\ref{eq:err}), Assumption~\ref{ass:1}(i), Step 1 and the law of large numbers, $N^{-1}\sum_iW_i(\gamma)'QW_i(\gamma)\to_p\Sigma_W$ and $N^{-1}\sum_iW_i(\gamma)'Q\varepsilon_i\to_p\E W_i(\gamma)'Q\varepsilon_i$. By the law of iterated expectations and Lemma~\ref{lem:score},
\[
\E W_i(\gamma)'Q\varepsilon_i=\E\big[\E\big(W_i(\gamma)'Q\varepsilon_i\mid\mathcal G_i\big)\big]=-\sigma^2\E C^w_i(\rho_0) .
\]
Since $\Sigma_W$ is nonsingular and matrix inversion is continuous, $\plim(\hat\theta-\theta_0)=-\sigma^2\Sigma_W^{-1}\E C^w_i(\rho_0)$.

\textit{Step 3: the partitioned form.} For any vector $u$, $u'\Sigma_Wu=\E\|QW_i(\gamma)u\|^2\ge0$, so $\Sigma_W$ is positive semidefinite and, being nonsingular, positive definite. Hence $\Sigma_{VV}$ and the Schur complement $\Sigma_{LL\cdot V}=\Sigma_{LL}-\Sigma_{LV}\Sigma_{VV}^{-1}\Sigma_{VL}$ are positive definite. Since $\Sigma_{LV}\Sigma_{VV}^{-1}=\Lambda'$, the partitioned inverse formula gives
\[
\Sigma_W^{-1}=\begin{pmatrix}\Sigma_{LL\cdot V}^{-1}&-\Sigma_{LL\cdot V}^{-1}\Lambda'\\[2pt]-\Lambda\Sigma_{LL\cdot V}^{-1}&\Sigma_{VV}^{-1}+\Lambda\Sigma_{LL\cdot V}^{-1}\Lambda'\end{pmatrix}.
\]
The last $k+l$ elements of $\E C^w_i(\rho_0)$ are zero, and its first two elements are $\E C_i(\rho_0)$. Hence
\[
\plim(\hat\rho-\rho_0)=-\sigma^2\Sigma_{LL\cdot V}^{-1}\E C_i(\rho_0),\qquad
\plim(\hat\beta-\beta_0)=\sigma^2\Lambda\Sigma_{LL\cdot V}^{-1}\E C_i(\rho_0)=-\Lambda\,\plim(\hat\rho-\rho_0).
\]
If $k=0$, $W_i(\gamma)=L_i(\gamma)$ and $\Sigma_{LL\cdot V}=\Sigma_{LL}$. \hfill$\square$

\subsection{Moments under Assumption~\ref{ass:2}}\label{app:mom}

Throughout this subsection we condition on $a_i$. Let $\mu=a_i/(1-\bar\phi)$, $u_t=y_t-\mu$, $q_t=(d_t-p)y_{t-1}$ and $e_t=\varepsilon_t+\rho_{2,0}q_t$. By \eqref{A:phidec}, $\phi_ty_{t-1}=\bar\phi y_{t-1}+\rho_{2,0}q_t$, so $y_t=a_i+\bar\phi y_{t-1}+e_t$. Since $a_i=(1-\bar\phi)\mu$,
\begin{equation}\label{A:urec}
	u_t=\bar\phi\,u_{t-1}+e_t .
\end{equation}
Let $\mathcal F_t$ be generated by $a_i$ and $\{y_s,d_s,\varepsilon_s\}_{s\le t}$. Under Assumptions~\ref{ass:1} and~\ref{ass:2} (in particular, $y_0$ is independent of $z$), $d_t$, $\varepsilon_t$ and $\mathcal F_{t-1}$ are mutually independent. Because $y_0$ is drawn from the stationary distribution, $\{y_t\}$ is stationary.

\begin{lemma}\label{lem:mom}
	Under Assumptions~\ref{ass:1} and~\ref{ass:2}, and conditional on $a_i$, the following hold.
	(a) $\E(e_t\mid\mathcal F_{t-1})=0$, $\E(u_{t+k}\mid\mathcal F_t)=\bar\phi^ku_t$ for $k\ge0$, and $\E u_t=0$.
	(b) $\E y_t^2=\{\sigma^2+(1-\bar\phi^2)\mu^2\}/(1-m_2)$, $\E u_t^2=\{\sigma^2+\rho_{2,0}^2p(1-p)\E y_t^2\}/(1-\bar\phi^2)$, and $\E u_tu_{t-k}=\bar\phi^{k}\E u_t^2$ for $k\ge0$.
	(c) $\E q_t=0$, $\E q_t^2=p(1-p)\E y_t^2$, $\E q_tq_s=0$ for $s\ne t$, and $\E q_t\varepsilon_s=0$ for all $s,t$.
	(d) $\E u_{s-1}q_t=0$ for $s\le t$, while $\E u_{s-1}q_t=\bar\phi^{s-1-t}\rho_{2,0} p(1-p)\E y_t^2$ for $s>t$.
	
	\noindent Moreover, without conditioning on $a_i$, $\E y_{i,t}^2=\{\sigma^2+(1+\bar\phi)(1-\bar\phi)^{-1}\E a_i^2\}/(1-m_2)$, so that $\psi$ in (\ref{eq:psi}) equals $\rho_{2,0}^2p(1-p)\E y_{i,t}^2/\sigma^2$, and $\E(y_{i,t}-\mu_i)^2=\sigma^2(1+\psi)/(1-\bar\phi^2)$, where $\mu_i=a_i/(1-\bar\phi)$.
\end{lemma}

\begin{proof}
	(c) Since $d_t$ is independent of $\mathcal F_{t-1}$, $\E q_t=\E(d_t-p)\,\E y_{t-1}=0$ and, by \eqref{A:d2} and stationarity, $\E q_t^2=p(1-p)\E y_t^2$. For $s<t$, $q_s$ and $y_{t-1}$ are $\mathcal F_{t-1}$-measurable, so $\E q_tq_s=\E(d_t-p)\,\E[y_{t-1}q_s]=0$. For the cross moments with the errors: if $s<t$, $\E q_t\varepsilon_s=\E(d_t-p)\,\E[y_{t-1}\varepsilon_s]=0$; if $s=t$, $\E q_t\varepsilon_t=\E(d_t-p)\,\E\varepsilon_t\,\E y_{t-1}=0$; if $s>t$, $\varepsilon_s$ is independent of $\mathcal F_t$, so $\E q_t\varepsilon_s=0$.
	
	(a) By the independence of $(d_t,\varepsilon_t)$ from $\mathcal F_{t-1}$ and \eqref{A:d1}, $\E(e_t\mid\mathcal F_{t-1})=\E\varepsilon_t+\rho_{2,0}y_{t-1}\E(d_t-p)=0$. Hence, by \eqref{A:urec}, $\E(u_{t+1}\mid\mathcal F_t)=\bar\phi u_t$, and repeated use of the tower property gives $\E(u_{t+k}\mid\mathcal F_t)=\bar\phi^ku_t$. Taking expectations with $k=1$ and using stationarity, $(1-\bar\phi)\E u_t=0$, so $\E u_t=0$ since $|\bar\phi|<1$ by \eqref{A:m2}.
	
	(b) Squaring \eqref{A:urec}, $u_t^2=\bar\phi^2u_{t-1}^2+2\bar\phi u_{t-1}e_t+e_t^2$. By (a), $\E u_{t-1}e_t=0$, and by (c), $\E e_t^2=\sigma^2+\rho_{2,0}^2p(1-p)\E y_t^2$. By stationarity,
	\[
	(1-\bar\phi^2)\E u_t^2=\sigma^2+\rho_{2,0}^2p(1-p)\E y_t^2 .
	\]
	Since $\E u_t=0$, $\E y_t^2=\E u_t^2+\mu^2$. Substituting and using $1-\bar\phi^2-\rho_{2,0}^2p(1-p)=1-m_2$ from \eqref{A:m2} gives the expression for $\E y_t^2$. For $k\ge0$, by (a), $\E u_tu_{t-k}=\E[\E(u_t\mid\mathcal F_{t-k})u_{t-k}]=\bar\phi^{k}\E u_t^2$.
	
	(d) If $s\le t$, $u_{s-1}$ is $\mathcal F_{t-1}$-measurable, so $\E u_{s-1}q_t=\E(d_t-p)\,\E[u_{s-1}y_{t-1}]=0$. If $s>t$, (a) with $k=s-1-t$ gives $\E u_{s-1}q_t=\bar\phi^{s-1-t}\E u_tq_t$, and by \eqref{A:urec}, the case $s=t$ and (c),
	\[
	\E u_tq_t=\bar\phi\,\E u_{t-1}q_t+\E\varepsilon_tq_t+\rho_{2,0}\E q_t^2=\rho_{2,0}p(1-p)\E y_t^2 .
	\]
	For the unconditional moments, average (b) over $a_i$, using $\mu_i^2=a_i^2/(1-\bar\phi)^2$ and $(1-\bar\phi^2)/(1-\bar\phi)^2=(1+\bar\phi)/(1-\bar\phi)$. Substituting the result into $\rho_{2,0}^2p(1-p)\E y_{i,t}^2/\sigma^2$ gives (\ref{eq:psi}), and averaging the expression for $\E u_t^2$ gives $\E(y_{i,t}-\mu_i)^2=\sigma^2(1+\psi)/(1-\bar\phi^2)$.
\end{proof}

\subsection{Proof of Theorem~\ref{thm:thr}}\label{app:thr}

The proof works with the reparametrisation
\begin{equation}\label{A:repar}
	y_t=a_i+\bar\phi\,y_{t-1}+\rho_{2,0}q_t+\varepsilon_t,\qquad q_t=(d_t-p)y_{t-1},
\end{equation}
obtained by adding and subtracting $p\rho_{2,0}y_{t-1}$. By (\ref{eq:numerator}), the score bias is proportional to $(1,p)'$, so in the new parametrisation it loads entirely on $y_{t-1}$. By Lemma~\ref{lem:mom}(c) and (d), $q_t$ is uncorrelated with $y_{t-1}$, with every error, and with $q_s$ for $s\ne t$. The only link between the two regressors is that $q_t$ raises later outcomes, which makes it correlated with the time mean of $y_{t-1}$. This correlation is of order $T^{-1}$, and it is the only channel through which the bias reaches $\hat\rho_2$.

Write $x=\kappa_T(\bar\phi)/\{T(T-1)\}$ and $P=p(1-p)\E y_{i,t}^2$, so that $\rho_{2,0}^2P=\sigma^2\psi$ by Lemma~\ref{lem:mom}, and $\kappa_T(\bar\phi)/T^2=c_Tx$. By \eqref{A:m2}, $|\bar\phi|<1$, so Lemma~\ref{lem:h}(g) applies at $\bar\phi$.

\textit{Step 1: reparametrisation.} Let $M=\begin{pmatrix}1&0\\-p&1\end{pmatrix}$ and $\ell^*_t=M\ell_t=(y_{t-1},q_t)'$, and let $L^*=LM'$. With $\rho^*=(\bar\phi,\rho_{2,0})'$, $\ell^{*\prime}_t\rho^*=\ell_t'\rho_0$, so $y=a_ie_T+L^*\rho^*+\varepsilon$. The within estimator based on $L^*$ is
\[
\hat\rho^*=\Big(\sum_iML_i(\gamma)'QL_i(\gamma)M'\Big)^{-1}\sum_iML_i(\gamma)'Qy_i=(M')^{-1}\hat\rho=(\hat\rho_1+p\hat\rho_2,\hat\rho_2)'=(\hat{\bar\phi},\hat\rho_2)'.
\]
Moreover, $Qy_i=QL^*_i\rho^*+Q\varepsilon_i$, so
\[
\hat\rho^*-\rho^*=\Big(\frac1{NT}\sum_iL^{*\prime}_iQL^*_i\Big)^{-1}\frac1{NT}\sum_iL^{*\prime}_iQ\varepsilon_i\ \to_p\ (\Sigma^*)^{-1}b^*,\qquad
\Sigma^*=T^{-1}\E\,L^{*\prime}QL^*,\quad b^*=T^{-1}\E\,L^{*\prime}Q\varepsilon,
\]
provided $\Sigma^*$ is nonsingular (Step 4).

\textit{Step 2: the vector $b^*$.} By Lemma~\ref{lem:score} and the law of iterated expectations, $\E L'Q\varepsilon=-\sigma^2T^{-1}\kappa_T(\bar\phi)\,(1,p)'$. Hence
\[
b^*=\frac1TM\,\E L'Q\varepsilon=-\frac{\sigma^2\kappa_T(\bar\phi)}{T^2}M\begin{pmatrix}1\\p\end{pmatrix}=-\sigma^2c_Tx\begin{pmatrix}1\\0\end{pmatrix}.
\]

\textit{Step 3: the matrix $\Sigma^*$.} By \eqref{A:onetilde}, the elements of $T^{-1}L^{*\prime}QL^*$ are $T^{-1}\sum_t\tilde y_{t-1}^2$, $T^{-1}\sum_t\tilde y_{t-1}\tilde q_t$ and $T^{-1}\sum_t\tilde q_t^2$. We compute their expectations conditional on $a_i$ using Lemma~\ref{lem:mom}, and then average over $a_i$.

(i) Since $\mu$ is constant over $t$, $\tilde y_{t-1}=\tilde u_{t-1}$. By \eqref{A:var}, \eqref{A:meanvar}, Lemma~\ref{lem:mom}(a),(b) and Lemma~\ref{lem:h}(c),
\[
\frac1T\E\Big(\sum_t\tilde u_{t-1}^2\,\Big|\,a_i\Big)
=\E u_t^2-\frac1{T^2}\Big(T\,\E u_t^2+2\sum_{k=1}^{T-1}(T-k)\bar\phi^{k}\E u_t^2\Big)
=\E u_t^2\;g_T(\bar\phi).
\]
Averaging over $a_i$, and using Lemma~\ref{lem:mom} and Lemma~\ref{lem:h}(g), $\Sigma^*_{11}=\sigma^2(1+\psi)c_T(1-2\bar\phi x)/(1-\bar\phi^2)$.

(ii) By \eqref{A:var} and Lemma~\ref{lem:mom}(c), $\E(\bar q^2\mid a_i)=T^{-2}\sum_t\E(q_t^2\mid a_i)=T^{-1}p(1-p)\E(y_t^2\mid a_i)$. Therefore $T^{-1}\E(\sum_t\tilde q_t^2\mid a_i)=c_Tp(1-p)\E(y_t^2\mid a_i)$, and averaging gives $\Sigma^*_{22}=c_TP$.

(iii) By \eqref{A:onetilde} and \eqref{A:double} with $a_t=u_{t-1}$ and $b_t=q_t$,
\[
\frac1T\sum_t\tilde y_{t-1}\tilde q_t=\frac1T\sum_{t=1}^Tu_{t-1}q_t-\frac1{T^2}\sum_{s=1}^T\sum_{t=1}^Tu_{s-1}q_t .
\]
By Lemma~\ref{lem:mom}(d), the first sum and the terms with $s\le t$ have zero expectation, and the terms with $s>t$ have expectation $\bar\phi^{s-1-t}\rho_{2,0}p(1-p)\E(y_t^2\mid a_i)$. By Lemma~\ref{lem:h}(b),
\[
\frac1T\E\Big(\sum_t\tilde y_{t-1}\tilde q_t\,\Big|\,a_i\Big)
=-\frac{\rho_{2,0}\kappa_T(\bar\phi)}{T^2}\,p(1-p)\E(y_t^2\mid a_i),
\]
and averaging gives $\Sigma^*_{12}=-c_Tx\rho_{2,0}P$. Collecting (i)--(iii),
\begin{equation}\label{A:Sstar}
	\Sigma^*=\begin{pmatrix}\dfrac{\sigma^2(1+\psi)c_T(1-2\bar\phi x)}{1-\bar\phi^2}&-c_Tx\rho_{2,0}P\\[8pt]-c_Tx\rho_{2,0}P&c_TP\end{pmatrix}.
\end{equation}

\textit{Step 4: $\Sigma^*$ is nonsingular.} From \eqref{A:Sstar}, using $\rho_{2,0}^2P=\sigma^2\psi$ and Lemma~\ref{lem:h}(g),
\begin{equation}\label{A:det}
	\det\Sigma^*=c_T^2P\sigma^2\,\frac{1-2\bar\phi x}{1-\bar\phi^2}\Big[1+\psi-\frac{\psi(1-\bar\phi^2)x^2}{1-2\bar\phi x}\Big]
	=c_T^2P\sigma^2\,\frac{1-2\bar\phi x}{1-\bar\phi^2}\,\big[1+\psi\{1+xB^N(\bar\phi,T)\}\big].
\end{equation}
Here $P>0$, because $p(1-p)>0$ and $\E y_{i,t}^2\ge\sigma^2/(1-m_2)>0$. By Lemma~\ref{lem:h}(g), $1-2\bar\phi x>0$ and $1+xB^N(\bar\phi,T)>0$, and $\psi\ge0$. Hence $\det\Sigma^*>0$.

\textit{Step 5: the probability limits.} The first column of $(\Sigma^*)^{-1}$ is $(\Sigma^*_{22},-\Sigma^*_{12})'/\det\Sigma^*$, and the second element of $b^*$ is zero. Hence, by Lemma~\ref{lem:h}(g),
\[
\plim(\hat{\bar\phi}-\bar\phi)=\frac{\Sigma^*_{22}b^*_1}{\det\Sigma^*}
=-\frac{(1-\bar\phi^2)x}{(1-2\bar\phi x)\,[1+\psi\{1+xB^N(\bar\phi,T)\}]}
=\frac{B^N(\bar\phi,T)}{1+\psi\{1+xB^N(\bar\phi,T)\}},
\]
and
\[
\plim(\hat\rho_2-\rho_{2,0})=\frac{-\Sigma^*_{12}b^*_1}{\det\Sigma^*}=\rho_{2,0}x\,\frac{\Sigma^*_{22}b^*_1}{\det\Sigma^*}=\rho_{2,0}x\,\plim(\hat{\bar\phi}-\bar\phi).
\]

\textit{Step 6: back to $\rho_{1,0}$.} Since $\hat\rho_1=\hat{\bar\phi}-p\hat\rho_2$ and $\rho_{1,0}=\bar\phi-p\rho_{2,0}$,
\[
\plim(\hat\rho_1-\rho_{1,0})=(1-p\rho_{2,0}x)\,\plim(\hat{\bar\phi}-\bar\phi).
\]
\hfill$\square$

\subsection{Proof of Theorem~\ref{thm:an}}\label{app:an}

Throughout, $C^w_i=C^w_i(\rho_0)$, $\hat\sigma^2=\hat\sigma^2(\theta_0)$ and $\bar C_N=\bar C_N(\rho_0)$, and
\[
m(\theta)=\plim\bar m_N(\theta)=\E\big[W_i(\gamma)'\tilde e_i(\theta)\big]+\E\big[\hat\sigma_i^2(\theta)\big]\,\E C^w_i(\rho).
\]
We take $\check\theta$ to be a minimiser of $\|\bar m_N(\theta)\|$ over $\Theta$. When the Newton iterations of Section~\ref{sec:corr} converge to a point of $\Theta$ at which $\bar m_N=0$, that point is such a minimiser. For a multi-index $j=(j_1,\dots,j_{k+l+2})\in\mathbb N_0^{k+l+2}$ we write $\theta^j=\prod_{m}\theta_m^{j_m}$ and $|j|=\sum_mj_m$.

\textit{Step 1: moments of the data.} By \eqref{A:sol}, each $y_t$ is a linear combination of $y_0$, $a_i$, the elements of $x_1,\dots,x_T$, and $\varepsilon_1,\dots,\varepsilon_T$. The coefficients are bounded in absolute value by a constant $K$ that depends only on $T$, $R$ and $\theta_0$. By Minkowski's inequality and Assumption~\ref{ass:1}(iii), $\E y_t^4<\infty$. Call the elements of $y_0,\dots,y_T$, $x_1,\dots,x_T$ and $\varepsilon_1,\dots,\varepsilon_T$ the \emph{data elements}. All of them have finite fourth moments, so, by the generalised H\"older inequality:
\begin{itemize}
	\item a product of at most two data elements, multiplied by a bounded function of $z_i$, has a finite second moment;
	\item a product of at most four data elements, multiplied by a bounded function of $z_i$, has a finite mean.
\end{itemize}

\textit{Step 2: the building blocks are polynomials in $\theta$.} Let $\Delta=\theta-\theta_0$. Since $\tilde e_i(\theta)=Q\varepsilon_i-QW_i(\gamma)\Delta$,
\begin{align*}
	W_i(\gamma)'\tilde e_i(\theta)&=W_i(\gamma)'Q\varepsilon_i-W_i(\gamma)'QW_i(\gamma)\Delta,\\
	(T-1)\,\hat\sigma_i^2(\theta)&=\varepsilon_i'Q\varepsilon_i-2\Delta'W_i(\gamma)'Q\varepsilon_i+\Delta'W_i(\gamma)'QW_i(\gamma)\Delta .
\end{align*}
By Step 2 of Section~\ref{app:score}, $A_{i,t}(\rho)$ is a polynomial in $\rho$ of degree at most $T-2$, with coefficients that are sums of products of the $d_{i,k}\in\{0,1\}$. Hence $C^w_i(\rho)$ is a polynomial in $\rho$ whose coefficients are bounded functions of $z_i$. Each of the three building blocks is therefore of the form
\begin{equation}\label{A:poly}
	f_i(\theta)=\sum_{j\in\mathcal J}\theta^j\,b_{i,j},
\end{equation}
where $\mathcal J$ is a finite set of multi-indices that does not depend on $i$, and, by Step 1 and Assumption~\ref{ass:1}(i), the $b_{i,j}$ are i.i.d.\ across $i$ with finite second moments. Partial derivatives and products of such polynomials are again of this form, with coefficients that have finite means.

\textit{Step 3: uniform convergence.} Let $f_i$ be as in \eqref{A:poly} with coefficients that have finite means, $\bar f_N(\theta)=N^{-1}\sum_if_i(\theta)$ and $f(\theta)=\sum_j\theta^j\E b_{i,j}$. Since $\Theta$ is compact, there is $B\ge1$ with $|\theta^j|\le B^{|j|}$ on $\Theta$, so
\[
\sup_{\theta\in\Theta}\|\bar f_N(\theta)-f(\theta)\|\le\sum_{j\in\mathcal J}B^{|j|}\Big\|\frac1N\sum_ib_{i,j}-\E b_{i,j}\Big\|\to_p0
\]
by the law of large numbers applied to finitely many coefficients. We refer to this as the \emph{polynomial argument}. Applied to the three building blocks, and using $\|ab-AB\|\le|a-A|\,\|b\|+|A|\,\|b-B\|$, it shows that $\sup_\Theta\|\bar m_N-m\|\to_p0$, where $m$ is continuous.

\textit{Step 4: the score at $\theta_0$, and consistency.} Since $\tilde e_i(\theta_0)=Q\varepsilon_i$, Lemma~\ref{lem:score} gives $\E W_i(\gamma)'Q\varepsilon_i=-\sigma^2\E C^w_i(\rho_0)$ and $\E\hat\sigma_i^2(\theta_0)=\sigma^2$, so $m(\theta_0)=0$ exactly, for every $T$. For $\epsilon>0$, let $c_\epsilon=\min\{\|m(\theta)\|:\theta\in\Theta,\|\theta-\theta_0\|\ge\epsilon\}$, which is positive because $\theta_0$ is the unique zero of $m$ in $\Theta$. With $\Delta_N=\sup_\Theta\|\bar m_N-m\|$,
\[
\|m(\check\theta)\|\le\|\bar m_N(\check\theta)\|+\Delta_N\le\|\bar m_N(\theta_0)\|+\Delta_N\le 2\Delta_N .
\]
Hence $\Pr(\|\check\theta-\theta_0\|\ge\epsilon)\le\Pr(2\Delta_N\ge c_\epsilon)\to0$.

\textit{Step 5: the Jacobian.} Let $J_N(\theta)=\partial\bar m_N(\theta)/\partial\theta'$ and $J(\theta)=\partial m(\theta)/\partial\theta'$. Since $\partial\tilde e_i(\theta)/\partial\theta'=-QW_i(\gamma)$,
\begin{equation}\label{A:Jac}
	J_N(\theta)=-\frac1N\sum_iW_i(\gamma)'QW_i(\gamma)+\hat\sigma^2(\theta)\,\nabla_{\theta'}\bar C_N(\rho)+\bar C_N(\rho)\,\nabla_{\theta'}\hat\sigma^2(\theta),\qquad
	\nabla_{\theta'}\hat\sigma^2(\theta)=-\frac2{N(T-1)}\sum_i\tilde e_i(\theta)'W_i(\gamma) .
\end{equation}
At $\theta_0$, Lemma~\ref{lem:score} and the law of large numbers give $\hat\sigma^2\to_p\sigma^2$, $\bar C_N\to_p\E C^w_i$, $\nabla_{\theta'}\bar C_N(\rho_0)\to_p\E\nabla_{\theta'}C^w_i$ (the coefficients of $C^w_i(\rho)$ are bounded, so differentiation and expectation can be interchanged), and
\[
\nabla_{\theta'}\hat\sigma^2(\theta_0)=-\frac2{T-1}\Big(\frac1N\sum_i\varepsilon_i'QW_i(\gamma)\Big)\to_p\frac{2\sigma^2}{T-1}\,\E C^w_i(\rho_0)' .
\]
Hence $J_N(\theta_0)\to_p-G$. The third term of $G$ arises because $\hat\sigma^2(\theta)$ is computed from the same residuals as the score, which at $\theta_0$ are correlated with the lagged dependent variable. Since the last $k+l$ elements of $C^w_i$ are zero, both correction terms are confined to the upper-left $2\times2$ block. Evaluated at $\check\theta$, where $\sum_iV_i(\gamma)'\tilde e_i(\check\theta)=0$, $-J_N(\check\theta)$ is the expression for $\hat G$ given after Theorem~\ref{thm:an}. By the polynomial argument, $J_N\to J$ uniformly on $\Theta$, with $J$ continuous and $J(\theta_0)=-G$, so for any $\bar\theta_N\to_p\theta_0$,
\begin{equation}\label{A:Jconv}
	\|J_N(\bar\theta_N)+G\|\le\sup_\Theta\|J_N-J\|+\|J(\bar\theta_N)-J(\theta_0)\|\to_p0 .
\end{equation}

\textit{Step 6: asymptotic normality and the variance estimator.} Adding and subtracting terms,
\[
\bar m_N(\theta_0)=\frac1N\sum_i\varphi_i+U_N,\qquad U_N=(\hat\sigma^2-\sigma^2)(\bar C_N-\E C^w_i(\rho_0)).
\]
By Step 4, $\E\varphi_i=0$, and $\E\|\varphi_i\|^2<\infty$ by Step 1, so $N^{-1/2}\sum_i\varphi_i\to_d\mathcal N(0,\Omega)$. Since $\sqrt N(\hat\sigma^2-\sigma^2)=O_p(1)$ and $\bar C_N-\E C^w_i(\rho_0)=o_p(1)$, $\sqrt NU_N=o_p(1)$. Since $\theta_0$ is interior and $\check\theta\to_p\theta_0$, the first-order condition $J_N(\check\theta)'\bar m_N(\check\theta)=0$ holds with probability approaching one, and since $J_N(\check\theta)\to_p-G$ is nonsingular, $\bar m_N(\check\theta)=0$. A row-by-row mean value expansion gives $0=\bar m_N(\theta_0)+\bar J_N(\check\theta-\theta_0)$, where each row of $\bar J_N$ is evaluated at a point between $\check\theta$ and $\theta_0$, so that $\bar J_N\to_p-G$ by \eqref{A:Jconv}. Hence
\[
\sqrt N(\check\theta-\theta_0)=-\bar J_N^{-1}\sqrt N\,\bar m_N(\theta_0)=G^{-1}\frac1{\sqrt N}\sum_i\varphi_i+o_p(1)\to_d\mathcal N(0,G^{-1}\Omega G^{-1\prime}).
\]
This proves part (a). For part (b), \eqref{A:Jconv} gives $\hat G=-J_N(\check\theta)\to_pG$. Define
\[
\varphi_i(\theta,s^2,c)=W_i(\gamma)'\tilde e_i(\theta)+s^2C^w_i(\rho)+c\,\big(\hat\sigma_i^2(\theta)-s^2\big),
\]
so that $\varphi_i=\varphi_i(\theta_0,\sigma^2,\E C^w_i(\rho_0))$ and $\hat\varphi_i=\varphi_i(\check\theta,\hat\sigma^2(\check\theta),\bar C_N(\check\rho))$. The matrix $N^{-1}\sum_i\varphi_i(\theta,s^2,c)\varphi_i(\theta,s^2,c)'$ is a polynomial in $(\theta,s^2,c)$ whose coefficients have finite means by Step 1, so by the polynomial argument it converges uniformly on compact sets to a continuous limit. Since $(\check\theta,\hat\sigma^2(\check\theta),\bar C_N(\check\rho))\to_p(\theta_0,\sigma^2,\E C^w_i(\rho_0))$, $\hat\Omega\to_p\Omega$, and hence $\hat V\to_pV$. \hfill$\square$

\subsection{Proofs for Section~\ref{sec:unknown}}\label{app:unknown}
\paragraph{Proof of Lemma~\ref{lem:ssr}} The data are generated with regimes $d_{i,t}(\gamma_0)$, so Steps 1--3 of Section~\ref{app:score} apply with $\phi_t=\rho_{1,0}+\rho_{2,0}d_t(\gamma_0)$, and give $\E(y_{t-1}\tilde\varepsilon_t\mid\mathcal G)=-\sigma^2A_t(\rho_0;\gamma_0)/T$. For any $\gamma$, $d_t(\gamma)$ and $v_t(\gamma)$ are $\mathcal G$-measurable, so, as in Step 4 of Section~\ref{app:score}, $\E(W(\gamma)'Q\varepsilon\mid\mathcal G)=-\sigma^2C^w(\rho_0,\gamma_0;\gamma)$. Since $Q(y-W(\gamma)\theta)=Q\varepsilon-Q(W(\gamma)\theta-W(\gamma_0)\theta_0)$, expanding the square and using $\E\varepsilon'Q\varepsilon=(T-1)\sigma^2$ gives (\ref{eq:ssrdecomp}). \hfill$\square$

\paragraph{Proof of Proposition~\ref{prop:cls}} By the polynomial argument of Section~\ref{app:an}, combined with the uniform laws of large numbers for classes indexed by the monotone indicators $\mathbb I\{z_{i,s}>\gamma\}$ \citep{andrews1994}, \citep[Section~2.4]{vdvw}, Lemma~\ref{lem:ssr} and the consistency of $(\tilde\rho,\tilde\sigma^2,\tilde\gamma)$, $S_N(\gamma)$ converges uniformly on $\Gamma$ to $c_0+D(\gamma)$. Assumption~\ref{ass:cls}(ii) and the argmax theorem \citep[Theorem~2.1]{neweymcfadden} give $\hat\gamma\to_p\gamma_0$. For the rate, the preliminary estimates enter $S_N(\gamma)-S_N(\gamma_0)$ only through terms weighted by $d_{i,t}(\gamma)-d_{i,t}(\gamma_0)$, which are $o_p(|\gamma-\gamma_0|)$ and hence dominated by the kink $D(\gamma)\ge C|\gamma-\gamma_0|$. The fluctuations are $O_p\{(|\gamma-\gamma_0|/N)^{1/2}\}$ by the bounded density of $z_{i,t}$, so the arguments of \citet{chan} and \citet[Lemma~A.5]{hansen2000}, or \citet[Theorem~3.2.5]{vdvw}, yield $\hat\gamma-\gamma_0=O_p(N^{-1})$. Finally, the fraction of observations with $z_{i,t}$ between $\hat\gamma$ and $\gamma_0$ is $O_p(N^{-1})$, so $\sup_\Theta\sqrt N\|\bar m_N(\theta;\hat\gamma)-\bar m_N(\theta;\gamma_0)\|=o_p(1)$, and the proof of Theorem~\ref{thm:an} applies at $\hat\gamma$, as in \citet[Theorem~3]{hansen2000}.

\hfill$\square$

\paragraph{Proof of Proposition~\ref{prop:shrink}} By Lemma~\ref{lem:ssr}, the corrected criterion behaves like that of a static panel, and the arguments of \citet[Theorems~1--2]{hansen2000}, adapted to panels as in \citet{hansen1999}, apply. Write $\gamma=\gamma_0+r/N^{1-2\alpha}$. About $N^{2\alpha}|r|$ observations are then misclassified, each contributing $(1-T^{-1})\delta_N'w^s_{i,t}w^{s\prime}_{i,t}\delta_N$ to the curvature and $\pm2N^{-\alpha}u_{i,t}$ to the fluctuations, where $\E(u_{i,t}\mid\mathcal G_i)=0$ by Lemma~\ref{lem:score}. By Assumption~\ref{ass:shrink}(ii) these contributions are asymptotically independent across units, so $N\{S_N(\gamma)-S_N(\gamma_0)\}\Rightarrow M_1|r|-2M_2^{1/2}W(r)$, the push from the preliminary estimates being of smaller order because $\tilde\rho-\rho_0=o_p(N^{-\alpha})$. The change of variables $r=(M_2/M_1^2)s$ turns the limit into $(M_2/M_1)\{|s|-2W(s)\}$, which gives part (a) by the argmax continuous mapping theorem. It also gives $LR_N(\gamma_0)\to_d\{M_2/(\sigma^2M_1)\}\sup_s\{2W(s)-|s|\}$, and $\sup_s\{2W(s)-|s|\}$ has the distribution of $\xi$ \citep{hansen2000}, which is part (b). \hfill$\square$
\end{document}